\pdfoutput=1
\documentclass[acmtog,screen,nonacm]{acmart}

\setcopyright{none}

\usepackage{graphicx}
\usepackage{amsmath,amsfonts,mathtools,bm}
\usepackage{booktabs}
\usepackage{subcaption}
\usepackage{xcolor}
\usepackage[ruled,vlined]{algorithm2e}
\usepackage{wrapfig}
\usepackage{needspace}
\usepackage{overpic}
\usepackage{tikz}
\usepackage{graphpap}
\usepackage{etoolbox}
\usepackage{pgfplots}
\pgfplotsset{compat=1.18}
\usetikzlibrary{external}
\IfFileExists{.localbuild}{\tikzexternalize[prefix=tikz-cache/]}{}
\usetikzlibrary{arrows.meta}
\usetikzlibrary{decorations.pathreplacing}
\usetikzlibrary{spy}
\usepackage{empheq}
\usepackage[most]{tcolorbox}
\tcbset{
  sdbox/.style={
    colback=gray!15,
    boxrule=0pt,
    arc=0pt,
    colbacktitle=gray!25,
    coltitle=black,
    left=2mm, right=2mm,
  },
}
\usepackage[normalem]{ulem}
\usepackage{todonotes}
\setuptodonotes{bordercolor=blue!10,color=blue!10}
\BeforeBeginEnvironment{wrapfigure}{\setlength{\intextsep}{0pt}}

\usepackage{pdfpages}

\newcommand{\R}{\ensuremath{\mathbb{R}}}

\newcommand{\gauss}[1]{\ensuremath{\mathcal{N}\left(#1\right)}}

\newcommand{\source}{\ensuremath{X}}
\newcommand{\target}{\ensuremath{Y}}
\newcommand{\match}{\ensuremath{T}}
\newcommand{\dual}{\ensuremath{\psi}}
\newcommand{\ndual}{\tilde{\dual}}
\newcommand{\bidual}{\ensuremath{\varphi}}

\newcommand{\Pow}{\ensuremath{\text{Pow}}}

\newcommand{\slice}{\ensuremath{\boldsymbol\omega}}

\NewDocumentCommand{\range}{m o}{\IfNoValueTF{#2}{\llbracket 1,#1\rrbracket}{\llbracket #1,#2\rrbracket}}
\newcommand{\defeq}{\vcentcolon=}

\DeclareMathOperator*{\argmin}{arg\,min}

\newcommand{\figref}[1]{Fig.~\ref{#1}}
\newcommand{\secref}[1]{Sec.~\ref{#1}}
\renewcommand{\eqref}[1]{Eq.~\ref{#1}}
\newcommand{\tabref}[1]{Tab.~\ref{#1}}
\newcommand{\appref}[1]{App.~\ref{#1}}
\newcommand{\algref}[1]{Alg.~\ref{#1}}

\SetKwFunction{quickselect}{QuickSelect}
\SetKwFunction{eigenvectors}{EigenVectors}
\SetKwFunction{uniformlyDraw}{UniformlyDraw}

\SetKwFunction{pickPivot}{PickPivot}

\newcommand{\pluseq}{\mathrel{+}=}

\SetKwFunction{bspMatch}{BSPMatching}
\SetKwFunction{partialMatch}{PartialBSPMatching}
\SetKwFunction{generalMatch}{GeneralBSPMatching}
\SetKwFunction{genSlice}{GenerateSliceDirection}
\SetKwFunction{assignmentSwap}{AssignmentSwap}
\SetKwFunction{quickCDF}{QuickCDF}
\SetKwFunction{partitionCDF}{PartitionCDFByDot}

\SetKwComment{Comment}{// }{}

\newcommand{\eg}{\emph{e.g.} }
\newcommand{\ie}{\emph{i.e.} }

\newcommand{\cand}{\ensuremath{\mathcal{N}}}
\newcommand{\moved}[1]{\ensuremath{\tilde{#1}}}

\newcommand{\cell}{\ensuremath{Q}}

\newcommand{\sn}[1]{\ensuremath{\|#1\|^2}}
\newcommand{\opt}{\match^\star}

\SetKwFunction{auctionMerge}{SparseAuction}
\SetKwFunction{cTransform}{CTransform}
\SetKwFunction{pdBspOt}{PrimalDualBSPOT}
\SetKwFunction{bestTwo}{BestTwo}
\SetKwFunction{bound}{Bound}
\DeclareMathOperator{\med}{med}
\SetKwFunction{kdTree}{KdTree}
\SetKwFunction{nearestNeighbor}{NearestNeighbor}
\SetKwFor{ParallelFor}{parallel for}{do}{end}

\definecolor{sourcecolor}{HTML}{66CC98}
\definecolor{targetcolor}{HTML}{A874DE}
\providecommand{\sourcecol}[1]{{\color{sourcecolor}#1}}
\providecommand{\targetcol}[1]{{\color{targetcolor}#1}}

\definecolor{plancolor1}{HTML}{FF00AA}
\definecolor{plancolor2}{HTML}{00B3FF}
\definecolor{plancolor3}{HTML}{FFB300}
\providecommand{\plancol}[2]{{\color{plancolor#1}#2}}

\newsavebox{\insetbox}

\graphicspath{{figures/}}

\begin{document}

\title{Scalable Exact Optimal Transport Assignments}

\author{Baptiste Genest}
\orcid{0009-0009-7718-5553}
\affiliation{
  \institution{Université Claude Bernard Lyon 1, CNRS, INSA Lyon}
  \country{France}
}
\email{baptiste.genest@liris.cnrs.fr}

\author{David Coeurjolly}
\orcid{0000-0003-3164-8697}
\affiliation{
  \institution{CNRS, Université Claude Bernard Lyon 1, INSA Lyon}
  \country{France}
}
\email{david.coeurjolly@cnrs.fr}

\begin{abstract}

The simplest formulation of the optimal transport problem is about seeking the assignment between two point clouds of the same size that minimizes a pair-wise transport cost. In this combinatorial setting, exact solvers fail to scale to very large instances. Fast approximations either are not one-to-one mappings or do not control the quality of their output. In this paper, we combine fast random bijections with the dual of the matching problem to drastically improve quality while maintaining near-linear runtimes. In the low-dimensional geometric setting, we show that a few hundred lines of \texttt{C++} are enough to compute guaranteed $\epsilon$-solutions between hundreds of thousands of points in seconds. Typically, our method is able to recover the certified global minimum between two sets of 1M points in less than a minute when points do not overlap, on a standard CPU. Our algorithm, and its performance, also extend to partial optimal transport and persistence diagram matching.

\end{abstract}



\begin{teaserfigure}
  \centering
  \setlength{\fboxsep}{0pt}%
  \setlength{\fboxrule}{0.5pt}%
  \setlength{\tabcolsep}{2pt}%
  \begin{tabular}{@{}ccc@{}}
    \fcolorbox{black!20}{white}{\includegraphics[width=0.325\linewidth]{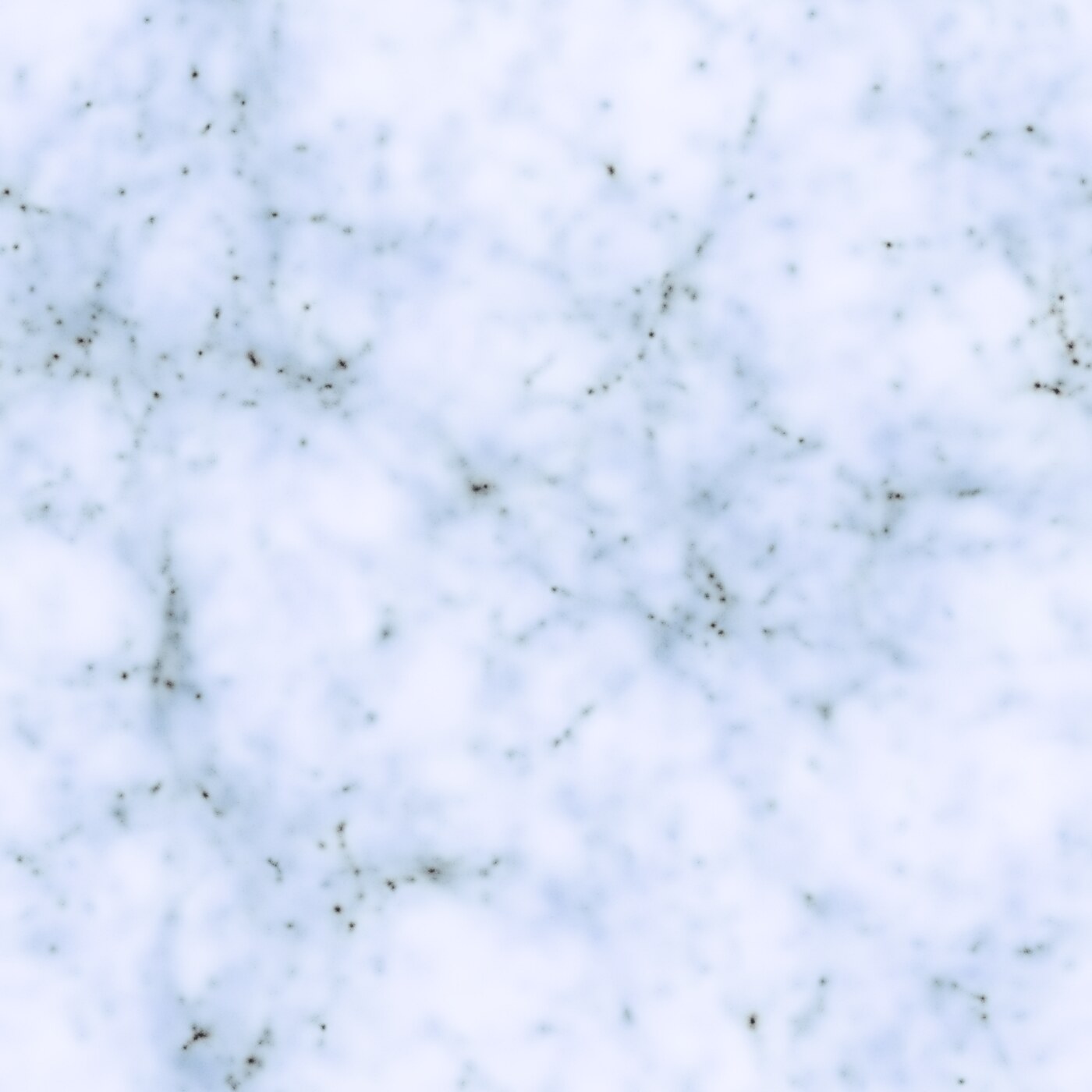}} &
    \fcolorbox{black!20}{white}{\includegraphics[width=0.325\linewidth]{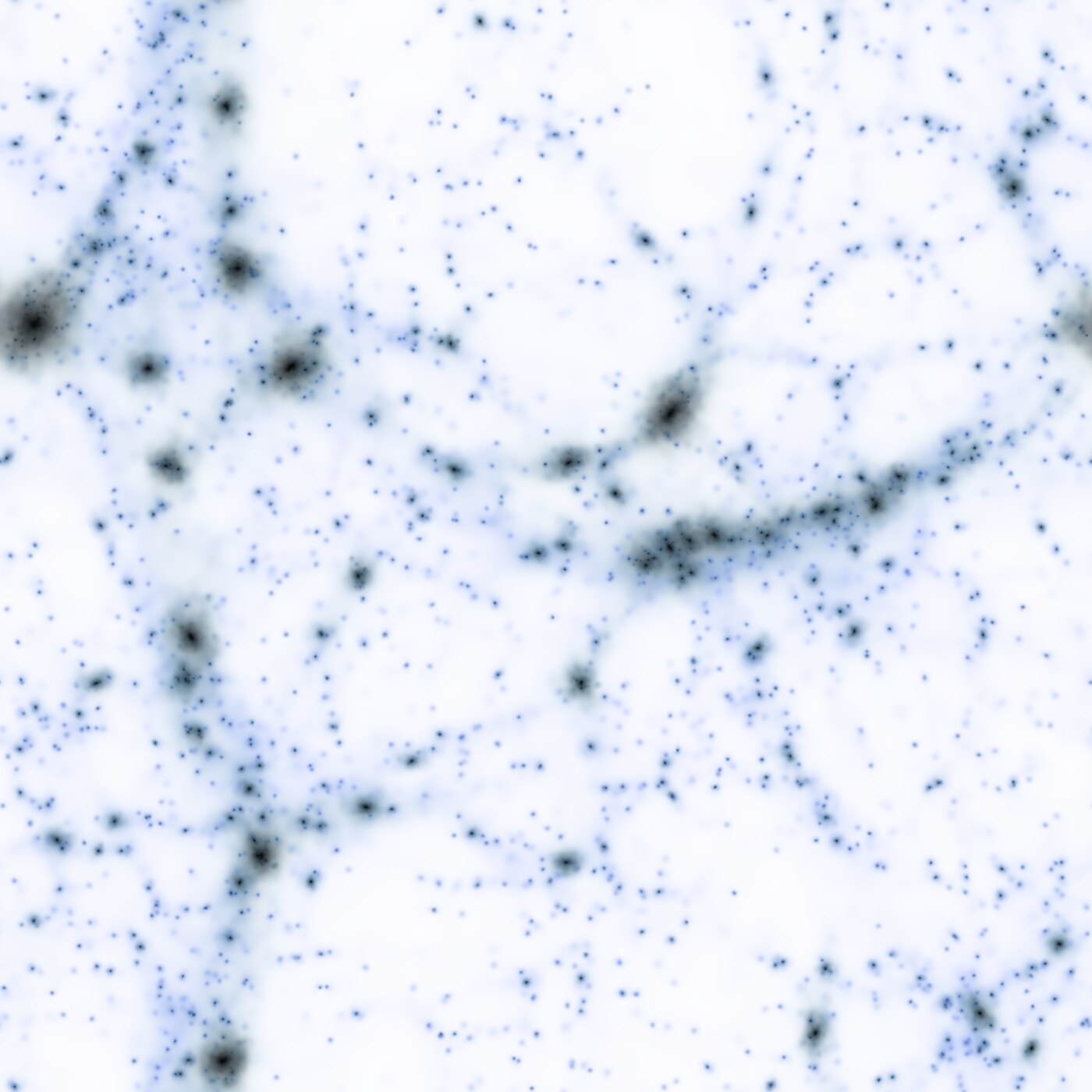}} &
    \fcolorbox{black!20}{white}{\includegraphics[width=0.325\linewidth]{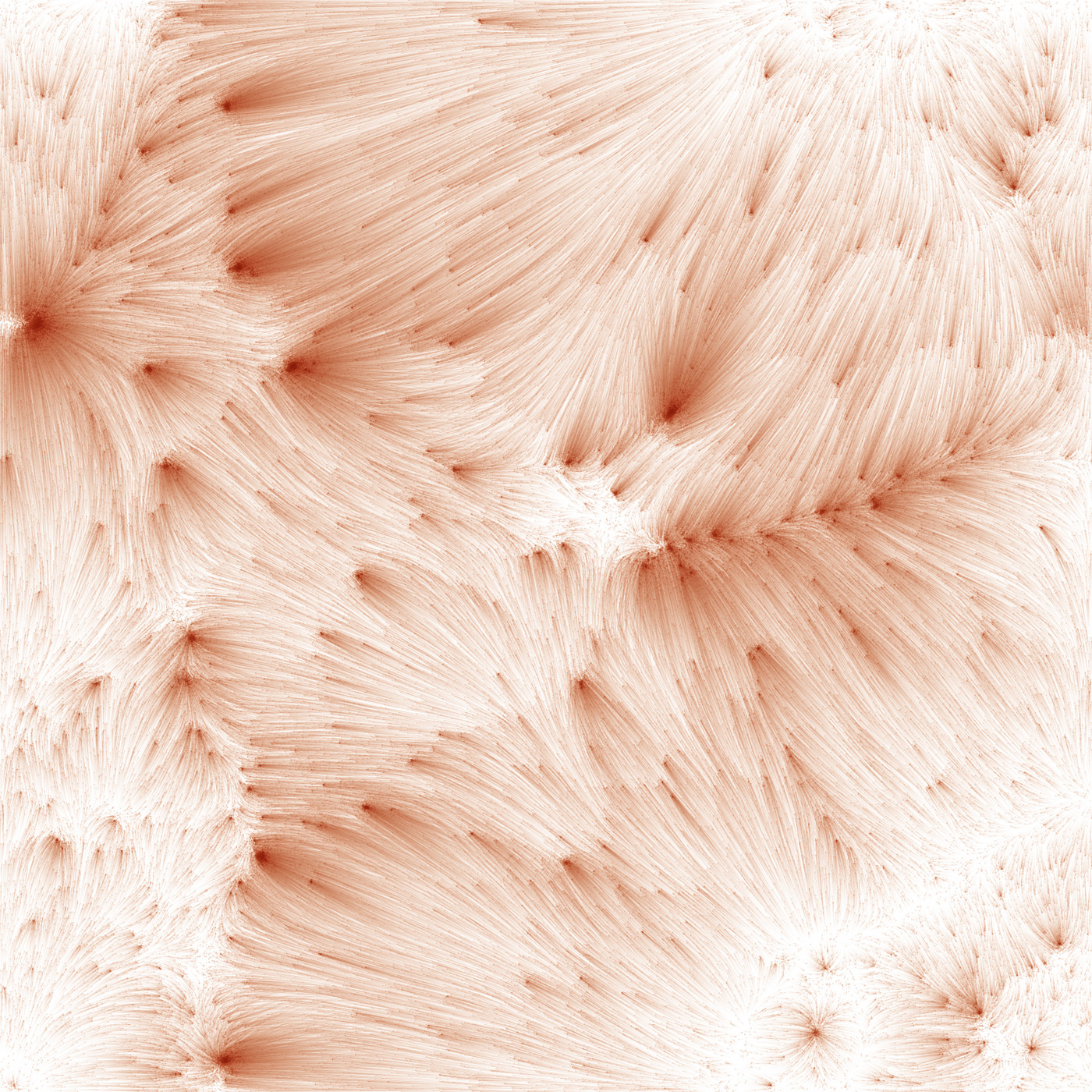}} 
  \end{tabular}
  \caption{In this example, given two point clouds of the same size, here two 1M point clouds (shown with accumulated densities, source --left--, target --center--) coming from large N-body simulations \cite{villaescusa2021camels}, we reach the optimal assignment (right), in 41\,s on a standard 8-core CPU. To the best of our knowledge, no prior solver is able to converge on an instance of this size within a reasonable time or memory budget.} 
  \label{fig:teaser}
\end{teaserfigure}

\maketitle

\section{Introduction}

Defining a meaningful notion of geometric correspondence between two sets of $n$ points $\source, \target \subset \R^d$ is a natural problem in many applications. A naive idea is to send each point of $\source$ to its nearest neighbor in $\target$. However, one may quickly realize that this solution is unsatisfactory.
For instance, if $\source$ is very far from $\target$, all points in $\source$ will eventually share the same nearest neighbor and the matching will collapse all the geometry of $\source$ into a single point of $\target$.
A simple solution to avoid this issue is to forbid that two points of $\source$ can be matched to the same point in $\target$. The one-to-one mapping that minimizes the total distance that each point has to move is the solution to the Optimal Transport (OT) problem.
Formally, this may be written as finding the assignment $\opt$ that solves:
\begin{equation}
    \label{eq:mongepb}
    \argmin_{\match \in \Sigma_n} C(\match) \defeq \sum_{i =1}^n c(x_i,\match(x_i))\,.
\end{equation}

This notion of geometric correspondence between sets of points, and its many generalizations (between weighted points, continuous densities, etc.) has become a fundamental tool in many fields of pure and applied mathematics. In particular, in machine learning, the distance it induces yields a meaningful measure of similarity between distributions.
In geometry and graphics, OT has been used for transferring colors between images, shape registration, fluid simulation, and more \cite{bonneel2023survey}.

While appealing, exact solutions, or very precise approximations, to \eqref{eq:mongepb} are either known only in too simplistic settings (\eg between Gaussians) or too hard to compute on very large instances.
The difficulty of the assignment problem comes from the combinatorial nature of the set of assignments.
Recently, fast recursive constructions have appeared as tractable alternatives to efficiently explore the set of assignments, at the price of possibly large approximations with respect to the optimal solution. 

In this paper, we combine the well-known tools coming from the dual of the associated linear programming problem and those fast recursive constructions to drastically improve the quality of the result while always ensuring bijectivity.
To do so, we first recall the required background in linear programming, and how BSP (Binary Space Partitioning) matchings provide very scalable random assignments of decent quality. Then we show how the auction algorithm provides a very powerful tool to combine assignments, with guarantees, while producing dual variables. Finally, we use the dual variables as a way to propose relevant candidates and to progressively align $\source$ and $\target$ to massively improve the relevance of BSP matchings when iteratively repeating this process. We show that this simple procedure is able to yield arbitrarily accurate assignments at a scale and speed never achieved before, to the best of our knowledge.
We finally study and compare the numerical performance of this algorithm to the state of the art and show its relevance for various applications.

\section{Related work}

General reviews of applied and numerical optimal transport can be found in the books of \citet{peyre2019computational} and \citet{santambrogio2015optimal}. \citet{khamis2024scalable} survey scalable techniques for machine learning, and its uses in computer graphics are surveyed by \citet{bonneel2023survey}. We focus mainly here on methods that produce assignments between point sets, or explicit transport plans.

\paragraph{Combinatorial assignment solvers.}
We first review methods that solve a generic linear assignment problem, without assumptions on the cost.
The Hungarian method \cite{kuhn1955hungarian} solves the assignment problem in $O(n^3)$ time \cite{tomizawa1971some}. The network simplex exploits the bipartite structure of the problem \cite{kovacs2015minimum} to solve the more general transport problem with a similar complexity but faster runtimes. The auction algorithm of \citet{bertsekas1988auction,bertsekas1990auction} uses the dual economic interpretation of the problem by making sources bid on target points. This yields an assignment in which each point is mapped to an $\varepsilon$-best match, in $O(n^2/\varepsilon)$. This algorithm can be made more efficient by diminishing the values of $\varepsilon$ across rounds \cite{bertsekas1988dual,gabow1989faster}.

\paragraph{Geometric matching.}
In the case where the matching cost is given by a distance, geometric structures are natural tools to speed up algorithms.
In this setting, the Hungarian method can be accelerated with dynamic weighted nearest neighbor structures \cite{vaidya1989geometry}. Weighted kd-tree queries have also been used for bids of an auction for Topological Data Analysis \cite{jea_hera}.
Theoretical near-linear algorithms exist but only provide $(1+\epsilon)$-approximations \cite{agarwal2022deterministic}. \citet{gattani2023robust} propose an exact geometric matching algorithm that is only able to reach assignments up to tens of thousands of points in practical time in 2D.

\paragraph{Restricted-support solvers.}
To avoid the burden of considering all possible pairs of points, some methods restrict solvers to a subset of relevant candidate edges.
In linear programming, this is known as column generation \cite{desaulniers2005column}. The shortlist method of \citet{gottschlich2014shortlist} restricts the network simplex to the cheapest targets of each source before a final exhaustive pricing. Multiscale approaches propagate sparse supports from coarse to fine scales \cite{oberman2020solution,gerber2017multiscale}, and \citet{schmitzer2016sparse} certifies optimality through geometric shielding neighborhoods.
Recently, \citet{xia2026memory} solve a hierarchy of restricted LPs on GPU with a first-order solver. The returned plan is very sparse but not an assignment, slightly infeasible, and rounding it to a feasible plan makes it dense \cite{altschuler2017near}.
Our work draws inspiration from these methods by using an auction algorithm to merge several random bijections by only considering edges that have been proposed by a BSP matching.

\paragraph{Entropic dual methods and semi-discrete OT.}
Instead of solving the primal (assignment) problem, many fundamental methods consider the dual problem. Allowing blurring with entropic regularization drastically simplifies the problem with simple closed-form iterations that can be performed on GPU \cite{cuturi2013sinkhorn}. 
Using a multiscale approach and a clever GPU implementation of symbolic matrices, \citet{feydy2019fast} reach a very scalable method in low dimension.
From the dual potentials, one can recover a (generally dense) blurred coupling, or a gradient flow, rather than assignments. 

The \emph{semi}-discrete problem considers the case where one of the two measures is a continuous density. With quadratic cost, the dual variables coincide with the weights of a Laguerre/power diagram and the globally optimal map is found by maximizing a concave potential \cite{aurenhammer1987power,aurenhammer1998minkowski}. Several very efficient and scalable numerical methods have been developed for this problem \cite{merigot2011multiscale,levy2015numerical,kitagawa2019convergence}, which can handle tens of millions of points in cosmology \cite{levy2021fast}. 

\paragraph{Fast approximate assignments.}
Sliced approaches \cite{rabin2011wasserstein,bonneel2015sliced} approximate the optimal transport problem from (trivial) one-dimensional OT computations along random lines. One can produce an assignment by keeping a single projection \cite{mahey2023fast}. Space-filling curves \cite{li2023hilbert}, kd-tree matchings \cite{nurbekyan2020no,negrini2024applications} and hierarchical refinement \cite{halmos2025hiref} similarly produce bijections from joint recursive partitions of the points. BSP-OT \cite{genest2025bspot} generalizes kd-tree matchings to random BSP trees and beyond the bijective case to partial and non-uniform couplings. Importantly, \citet{genest2025bspot} then merge many such assignments into a single one of higher quality using a simple greedy algorithm. We extend this approach in this work. 
To the best of our knowledge, none of these fast approaches provides a certificate on the quality of its result. 

\section{Background}

\subsection{The Linear Programming (LP) view}
\label{sec:LP}
In order to avoid working on a combinatorial problem, \eqref{eq:mongepb} can be rewritten as an LP problem \cite{peyre2019computational} by allowing mass to split. Indeed, one can replace an assignment, \ie which point goes to which point, by a transport plan $\pi \in [0,1]^{n\times n}$, \ie $\pi_{ij}$ indicates how much of the mass of $x_i$ is sent to $y_j$. With this view, \eqref{eq:mongepb} can be written as 
\begin{equation}
    \label{eq:primal}
\begin{gathered}
    \min_{\pi \in [0,1]^{n\times n}} \sum_{i=1}^n \sum_{j=1}^n c(x_i,y_j) \pi_{ij}  \\
    \text{s.t. } \quad \forall j,\ \sum_i \pi_{ij} = 1, \quad \forall i,\ \sum_j\pi_{ij} = 1\,,
\end{gathered}
\end{equation}
where the constraints ensure mass preservation. One can show that \eqref{eq:primal} always admits an optimal solution that is a permutation matrix, hence in the form of \eqref{eq:mongepb}, \ie $\pi^{\star}_{ij} = 1 \iff \opt(x_i) = y_j$. Approximate solvers based on this approach will not provide a (one-to-one) assignment in general.
Hence, we will not make use of this formalism directly but will use its dual.
Standard duality arguments yield the following problem: 
\begin{equation}
    \label{eq:dual}
\begin{aligned}
    \max_{\bidual\in \R^n,\ndual \in \R^n} & \sum_{i=1}^n  \bidual_i + \sum_{j=1}^n \ndual_j \\
    \text{s.t. } \quad  \forall i,j \quad & \bidual_i + \ndual_j \leq c(x_i,y_j)\,,
\end{aligned}
\end{equation}
where $\bidual$ and $\ndual$ are called \textit{dual potentials}.
Intuitively, the economic interpretation is that $\bidual_i$ is the price a carrier charges to pick up the mass at $x_i$, and $\ndual_j$ the price it charges to deliver it at $y_j$. While trying to maximize the benefits, the constraints ensure that the prices stay competitive, \ie for any pair, the total price $\bidual_i + \ndual_j$ never exceeds the cost $c(x_i,y_j)$ of doing the transport oneself.

Note that, in the remainder of this document, we use an alternative sign convention for compatibility with the auction literature \cite{bertsekas1988auction}:
$$
\dual \defeq - \ndual, \qquad C(\bidual,\dual) \defeq \sum_{i=1}^n \bidual_i - \sum_{j=1}^n \dual_j\,.
$$

Since the two dual variables are bound by a constraint, if one is fixed the other can be deduced using the c-transform:
\begin{equation}
\label{eq:ctransf}
\dual^c_i = \min_j c(x_i,y_j) + \dual_j\,.
\end{equation}
One can check that $\bidual = \dual^c$ are the values that maximize $\bidual \mapsto C(\bidual,\dual)$ without violating any constraints. 

\begin{wrapfigure}[10]{r}{\dimexpr1.08in+4pt-\columnsep\relax}
    \raggedleft
    \makebox[\linewidth][r]{\begin{overpic}{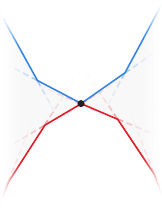}
    \put(11,82){$C(T)$}
    \put(25,60){$C(T^\star)$}
    \put(37,20){$C(\bidual,\dual)$}
    \end{overpic}}
\end{wrapfigure}
Finally, as illustrated in the inset, given an assignment $T$ and a pair of feasible dual potentials $(\bidual,\dual)$, a standard fact of linear programming is that the optimal value is contained between the values of the primal and dual problem:
\begin{equation}
    \label{eq:gap}
    \displaywidth=\dimexpr\displaywidth-1.08in-4pt\relax
    C(\bidual,\dual) \leq C(\opt) \leq C(T)\,.
\end{equation}
We will make use of this fact to provide a bound on the result we obtain, as well as a stopping criterion.

\subsection{BSP Matchings}
\label{sec:bsp}

In dimension 1, when the cost $c$ is convex, the optimal map can be computed in $O(n \log n)$ simply by sorting both lists of points and assigning the $i$-th point of $\source$ to the $i$-th point of $\target$. 
\citet{rabin2011wasserstein} generalize this property by defining Sliced Optimal Transport (SOT) as the average of the optimal cost along all possible directions. 
This proxy has advantages of its own but it is a poor approximation of the true OT because a lot of geometric information is lost when projecting along a single direction.

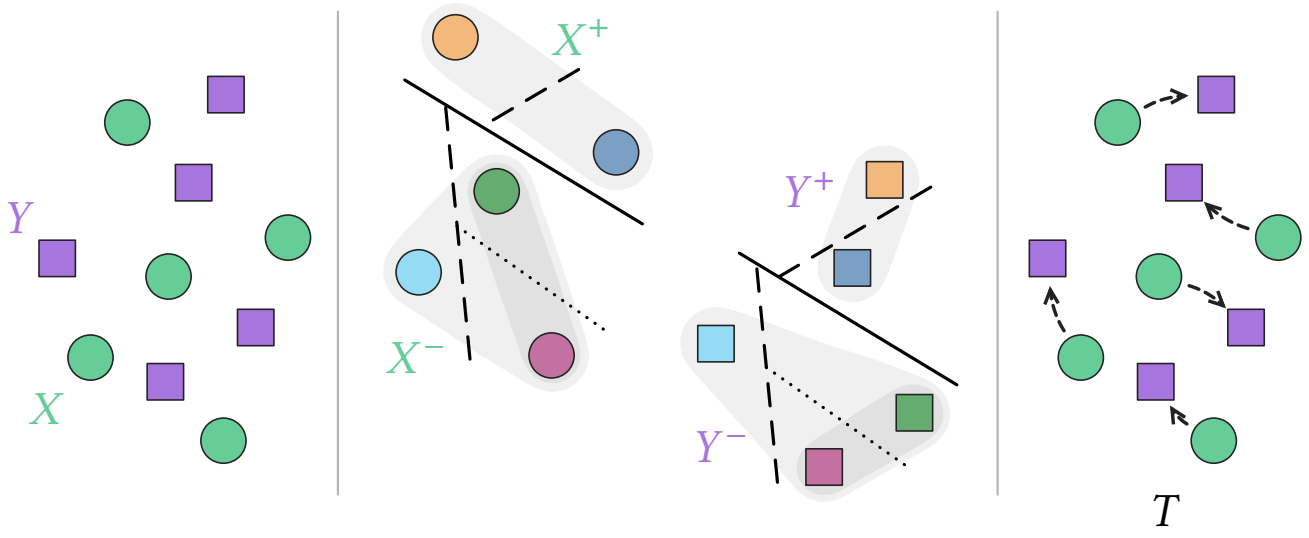
\begin{figure}
    \centering
    \begin{overpic}{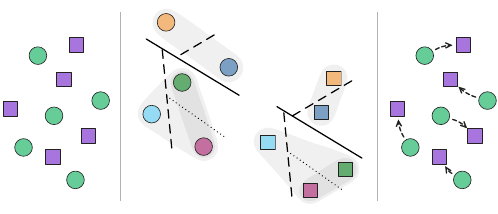}
    \put(0,8){$\sourcecol{\source}$}
    \put(-2,23){$\targetcol{\target}$}
    \put(41,37){$\sourcecol{X^+}$}
    \put(59,25){$\targetcol{Y^+}$}
    \put(28,12){$\sourcecol{X^-}$}
    \put(52,5){$\targetcol{Y^-}$}
    \put(88,0){$T$}
    \end{overpic}
    \caption{BSP matchings \cite{nurbekyan2020no,genest2025bspot} compute a random assignment between two point clouds (left). To do so, both point clouds are split along a direction into two balanced subgroups $\source^\pm,\target^\pm$. This process continues recursively until pairs of points are matched (right).}
    \label{fig:bsp_matching}
\end{figure}

To alleviate this issue, BSP matchings \cite{nurbekyan2020no,genest2025bspot} do not build the assignment right after projecting once but rather linearly split both point sets in two disjoint sets $\source = \source^- \cup \source^+$ and $\target = \target^- \cup \target^+$ (such that $|\source^{\pm}| = |\target^{\pm}|$), and then recursively match $\source^{\pm}$ to $\target^{\pm}$, that will in turn be sliced along a new direction. The recursion stops when a single point of $\source$ is matched to a single point of $\target$, hence ensuring an assignment that avoids losing information too early (see \figref{fig:bsp_matching} and \algref{alg:BSPOT_bij}).

\citet{genest2025bspot} propose an efficient heuristic to compute the slicing direction by approximating both clouds by Gaussians (by computing their mean and covariance matrices) $\gauss{\mu_X,\Sigma_X}$, $\gauss{\mu_Y,\Sigma_Y}$ at each step.
From this, the authors pick an eigenvector of $A_{\Sigma_X, \Sigma_Y}$, the closed-form optimal transport map between these Gaussians. 

We re-interpret this as a pre-alignment of $\source$ to $\target$ using an approximate map $A_{\Sigma_X,\Sigma_Y}$ to make the slices less likely to split related points. We extend this idea in \secref{sec:primal_dual} where the dual problem provides a much more precise registration.

\begin{algorithm}
\caption{\protect\bspMatch}
\label{alg:BSPOT_bij}
\KwData{$\source = \{x_1 \dots x_n\}$, $\target = \{y_1 \dots y_n\}$}
\KwResult{a bijection $\match : \source \rightarrow \target$}
\lIf{$n = 1$}{\Return{$\{x_1 \mapsto y_1\}$}}
$\slice \sim \gauss{0, I_d}$\;
$\slice_{\source} \gets A_{\Sigma_X,\Sigma_Y}\,\slice$\;
$\source^- \gets \{x\in \source,\ \langle \slice_{\source}, x\rangle \leq \med_{x'\in \source}\langle \slice_{\source}, x'\rangle\}$\;
$\target^- \gets \{y\in \target,\ \langle \slice, y\rangle \leq \med_{y'\in \target}\langle \slice, y'\rangle\}$\;
$\source^+ \gets \source\setminus \source^-$, \quad $\target^+ \gets \target\setminus \target^-$\;
\Return{\bspMatch{$\source^-,\target^-$} $\cup$ \bspMatch{$\source^+,\target^+$}}\;
\end{algorithm}

\section{Merging assignments via the sparse auction algorithm}
\label{sec:auction}

\citet{genest2025bspot} use a simple linear-time greedy algorithm to merge assignments provided by $B$ BSP matchings. However, as identified by the authors, this may lead to poor local minima of arbitrarily high relative error in pathological cases. 

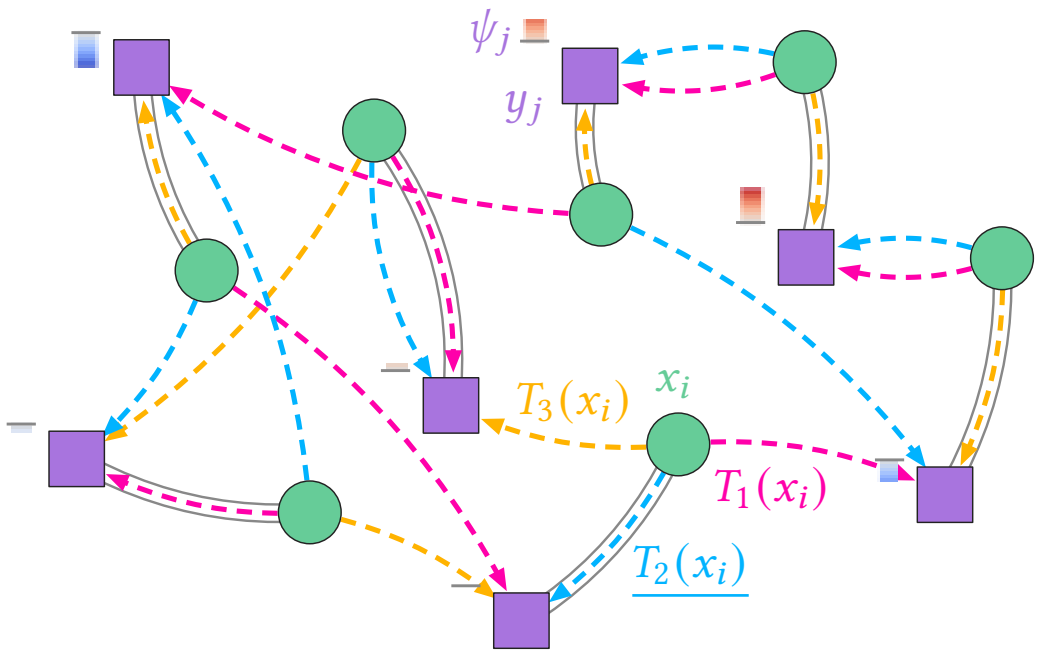
\begin{figure}
    \centering
    \begin{overpic}[width=0.9\linewidth]{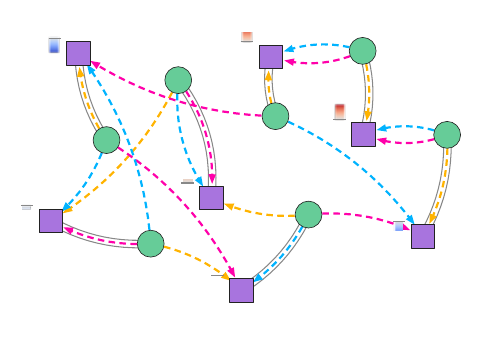}
    \put(44,60){$\targetcol{\dual_j}$}
    \put(47,54){$\targetcol{y_j}$}
    \put(60,30){$\sourcecol{x_i}$}
    \put(65,20.5){$\plancol{1}{T_1(x_i)}$}
    \put(58,14){$\plancol{2}{\underline{T_2(x_i)}}$}
    \put(48,28){$\plancol{3}{T_3(x_i)}$}
    \end{overpic}
    \vspace{-0.5cm}
    \caption{The auction algorithm finds an assignment, composed of a set of input edges, in which each point is mapped to an $\varepsilon$-best match among these edges. In our method, we use this property as a way to merge a set of bijections, which guarantees that a solution always exists. In this example, three plans (dashed arrows) are combined into one of higher quality (outlined arrows). The prices $\dual$ computed by the algorithm are one of the two dual potentials of the problem.}
    \label{fig:auction_merge}
\end{figure}

As a first step to solve this local minima issue, we start from the fact that the auction algorithm is able to extract, from all the possible pairings, an assignment arbitrarily close to the best possible arrangement \cite{bertsekas1988auction,bertsekas1990auction}. We refer to the choice of mapping $x_i$ to $y_j$ as a candidate edge $(i,j)$.
By restricting the auction algorithm to only consider candidates that are proposed by BSP matchings, we are able to build new assignments arbitrarily accurate on this subset of $O(nB)$ edges (instead of $n^2$). This \textit{sparse} auction algorithm is described in \appref{sec:sparse_auction} and illustrated in \figref{fig:auction_merge}.

To the best of our knowledge, the sparse auction algorithm has not been used before as a way to merge assignments. Previously, candidates for a point $x_i$ have been set as the result of a computation at a coarser scale \cite{schmitzer2013hierarchical}.
As a union of bijections, this candidate graph is, by definition, guaranteed to contain at least one feasible assignment.
\section{Exploiting dual potentials}
\label{sec:primal_dual}

\begin{figure*}
	\includegraphics{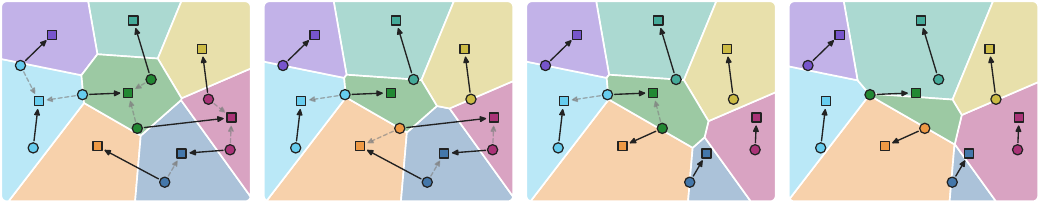}
    \caption{Our algorithm works with both primal (assignments) and dual (power diagram weights) variables. At each step, several BSP matchings are added to the set of candidate edges between $\source$ and $\target$. Then, the sparse auction algorithm recombines these edges to produce both a high quality matching (black arrows), and a set of dual variables. From those prices, each point of $\source$ is moved to the site $y_{j_i}$ of the power cell it currently belongs to (gray arrows) and $(i,j_i)$ is added to the set of candidates. The more accurate the dual weights are, the more the points in $\source$ become aligned with $\target$, which drastically increases the quality of the next BSP matchings, and vice-versa. If each cell of the power diagram contains a single point, or equivalently if the assignment matches $x_i$ to $y_{j_i}$, the optimum is reached (right-most).}
    \label{fig:primal_dual}
\end{figure*}

\subsection{Intuition of the dual potentials}

The auction algorithm \algref{alg:auction_merge} does not only provide an assignment, but also a set of prices $\dual$, one for each target point in $\target$. As discussed in \secref{sec:LP}, these prices are dual variables of the assignment problem.

In the quadratic semi-discrete optimal transport problem between a continuous density $\mu$ and a discrete target measure $\nu = \sum_j \nu_j \delta_{y_j}$, the dual variables have a natural geometric interpretation.
Indeed, $\dual$ corresponds to the weights associated with the Laguerre/power diagram of $\target$ \cite{aurenhammer1987power}:
\begin{equation}
\Pow_j(\dual) \defeq \{x \in\R^d, \text{s.t. } \sn{x-y_j} + \dual_j < \sn{x-y_k} + \dual_k, \forall k \neq j\}.
\end{equation}

\sbox{\insetbox}{\begin{overpic}{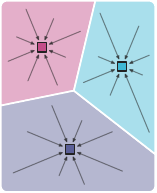}
\end{overpic}}
\begin{wrapfigure}[\numexpr\dimexpr\ht\insetbox\relax/\dimexpr\baselineskip\relax+1\relax]{r}{\dimexpr\wd\insetbox+4pt-\columnsep\relax}
    \raggedleft
    \makebox[\linewidth][r]{\usebox{\insetbox}}
\end{wrapfigure}
\noindent
The semi-discrete OT problem is solved when the following mass constraints are satisfied:
$$\displaywidth=\dimexpr\displaywidth-\wd\insetbox-4pt\relax
\forall j,\quad \int_{\Pow_j(\dual)} \mu(x) dx = \nu_j.
$$
While $\dual$ is not optimal, some cells have too much or too little mass.
From the dual potential, the optimal map is given by: $\opt(x) = y_j$, where $x \in \Pow_j(\dual)$, as illustrated in the inset.

To recover our purely discrete setting, one may consider the limit where the density $\mu$ concentrates on the points of $\source$, \ie $\mu \rightarrow \sum_{i=1}^n{\delta_{x_i}}$. The problem is now solved if each cell of $\Pow(\dual)$ contains exactly one point of $\source$, and the optimal map is still of the form:
\begin{equation}
    \label{eq:dual_match}
    T_\dual: x_i \mapsto y_{j_i}, \text{ where } x_i \in \Pow_{j_i}(\dual).
\end{equation}

In this discrete setting, we do not need to build the power diagram geometrically, but only to compute $\min_j \sn{x_i-y_j} + \dual_j$, which is equivalent to a nearest-neighbor query in a lifted space, as detailed in \algref{alg:c_transform}. In practice we use a dedicated kd-tree structure in $\R^d$, as detailed in \appref{sec:c_transform_bounds}. Hence, the c-transform runs in near $O(n \log n)$ time in low dimension.  As discussed in the supplementary material, we use a naive GPU search in higher dimension.

\begin{algorithm}
\caption{\protect\cTransform}
\label{alg:c_transform}
\KwData{$\source = \{x_1 \dots x_n\}$, $\target = \{y_1 \dots y_n\}$, potentials $\dual\in\R^n$}
\KwResult{$\bidual_i = \min_j c(x_i,y_j) + \dual_j$, edges $I$ to the argmins}
$\hat{y}_j \gets \left(y_j, \sqrt{\dual_j - \min_{j'} \dual_{j'}}\right)\in\R^{d+1}$, \quad $\forall j$\;
$\mathcal{T} \gets$ \kdTree{$\hat{y}_1 \dots \hat{y}_n$}\;
\ParallelFor{$i\in\range{n}$}{
    $j_i \gets$ \nearestNeighbor{$\mathcal{T}, (x_i, 0)$}\;
    $\bidual_i \gets c(x_i,y_{j_i}) + \dual_{j_i}$\;
}
\Return{$\bidual$, $I = \{(i, j_i),\ i\in\range{n}\}$}\;
\end{algorithm}

\subsection{A fixed-point algorithm}

From this geometric interpretation of the dual problem, we derive a fixed-point algorithm. 

Applying the sparse auction algorithm to a first set of BSP matchings will produce an assignment $T$ and a dual potential $\dual$ that are not optimal in general. However, the mapping $T_\dual$ from \eqref{eq:dual_match} can still be computed. Hence, even if $\tilde{\source} \defeq T_\dual(\source)$ is not equal to $\target$ right away, it is now much closer to it. Similarly, we interpret $I = \{(i,j_i)\}$ as a set of pairings suggested by the dual problem. 
Our key idea is then to iterate this process: $I$ is added to the set of edges that the next auction will consider and BSP matchings are now computed between $\tilde{\source}$ and $\target$, becoming more and more accurate as they are now less likely to split relevant pairs.
Note that the auction only evaluates the true cost $c$ with $\source$, not using $\tilde{\source}$.

\begin{algorithm}
\caption{\protect\pdBspOt}
\label{alg:pd_bspot}
\KwData{$\source = \{x_1 \dots x_n\}$, $\target = \{y_1 \dots y_n\}$, precision $\epsilon$}
\KwResult{$\match$ guaranteed $\epsilon$-optimal}
$\moved{\source} \gets \source$, \quad $\dual,\bidual \in \R^n$, \quad $\cand = \emptyset$ \;
\Repeat{$C(\match) - C(\bidual,\dual) \leq \epsilon\,C(\bidual,\dual)$}{
    \ParallelFor{$b\in\range{B}$}{
        $\cand \gets \cand \,\cup$ \bspMatch{$\moved{\source}, \target$}\;
    }
    $\match, \dual \gets$ \auctionMerge{$\cand, \match, \dual$}\;
    $\bidual, I \gets$ \cTransform{$\source, \target, \dual$}\;
    $\cand \gets \cand \cup I$, \quad $\moved{\source} \gets \target[I]$\;
}
\Return{$\match$}\;
\end{algorithm}
One can check that this process is indeed a fixed-point algorithm.
As long as $\dual$ is not optimal, $\match_\dual$ is not injective, and the next BSP matchings spread the collapsed points over distinct nearby targets.
If $\dual$ is optimal, then $\tilde{\source}$ and $\target$ coincide, in which case all BSP matchings return the identity.

Finally, as discussed above, computing $I$ is equivalent to computing the c-transform of $\dual$. Hence, by setting $\bidual = \dual^c$ we can now compute the dual objective $C(\bidual,\dual)$ giving us access to a precise duality gap $C(T) - C(\bidual,\dual)$ that we can use as a stopping criterion when a target precision is reached. 
This algorithm is described in \algref{alg:pd_bspot} and \figref{fig:primal_dual}, and we prove its convergence in \appref{app:cvg}.

\section{Partial Optimal Transport}

Partial optimal transport considers more targets than source points but does not require that all targets receive mass. The optimal map is an injective assignment.
Our algorithm extends to this setting by using the right analogues. 
Indeed, the associated LP problem now reads:
\begin{equation}
\label{eq:partial_LP_primal}
\begin{gathered}
    \min_{\pi \in [0,1]^{n\times m}} \sum_{i=1}^n \sum_{j=1}^m c(x_i,y_j) \pi_{ij}  \\
    \text{s.t. } \quad \forall j,\ \sum_i \pi_{ij} \leq 1, \quad \forall i,\ \sum_j\pi_{ij} = 1,
\end{gathered}
\end{equation}
and its dual:
\begin{equation}
    \label{eq:partial_dual}
\begin{aligned}
    \max_{\bidual\in \R^n,\dual \in \R_{\geq 0}^m} & \sum_{i=1}^n  \bidual_i - \sum_{j=1}^m \dual_j \\
    \text{s.t. } \quad  \forall i,j \quad & \bidual_i - \dual_j \leq c(x_i,y_j)\,,
\end{aligned}
\end{equation}
where the only difference with \eqref{eq:dual} is that one of the two dual variables is constrained to be nonnegative.

The first round uses the partial BSP matchings of \citet{genest2025bspot}, while later ones use balanced BSP matchings between the moved sources and the targets currently used, so unused targets only enter the candidates through the argmins of the c-transform.

\sbox{\insetbox}{\begin{overpic}{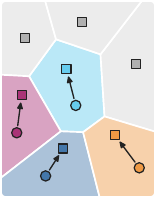}
\end{overpic}}
\begin{wrapfigure}[9]{r}{\dimexpr\wd\insetbox+4pt-\columnsep\relax}
    \raggedleft
    \makebox[\linewidth][r]{\usebox{\insetbox}}
\end{wrapfigure}
The auction algorithm also extends to this setting by simply adding a ``reverse'' phase \cite{bertsekas1993reverse} after the bidding (where unassigned targets can lower their price to become more attractive).
Intuitively, as displayed in the inset, at optimality, the power cells of the target points contain either a single source point or none.
We observe similar convergence behavior and runtimes as in the bijective case.

\section{Numerical study}
\label{sec:numerics}

All experiments were performed on an Intel(R) Xeon(R) W-2245 3.90\,GHz, with 8 cores, and an A5000 GPU (used by other solvers, ours being CPU only in low dimension). We discuss a GPU version for higher dimensions in the supplementary material. We provide our code in supplementary materials.

\subsection{Implementation details}
\paragraph{Warm start across iterations}
The auction uses the assignment and prices of the previous round. The c-transform queries also initialize their guess with the argmin of the previous iteration.

\paragraph{Auction annealing} Auction solvers traditionally use some form of annealing \cite{bertsekas1988dual} by progressively reducing the value of $\varepsilon$ across auction rounds. Instead of doing so at each call to the auction solver, we use the outer loop as the schedule. We do so by setting $\varepsilon$ for the $(r+1)$-th iteration as:
\begin{equation}
\label{eq:eps_schedule}
    \varepsilon_{r+1} = \frac{\sigma}{n}\big(C(\match_r) - C(\bidual_r,\dual_r)\big)
\end{equation}
with $\varepsilon_0 = \frac{\sigma}{n}\,C(\match_{\text{BSP}})$, where $\match_{\text{BSP}}$ is the first BSP matching,
to automatically adjust the annealing to the difficulty of the instance (with $\sigma \in (0,1)$, set to $\frac18$ in our experiments).

\paragraph{Second c-transform} Before computing the LP gap for the stopping criterion, we compute the c-transform with respect to the other variable $\dual^c$ to make the gap tighter. This is optional as it does not change the returned assignment but makes the gap tighter and enables earlier termination.

\paragraph{BSP matchings memory} To limit the size of the candidate edges, we only keep the candidates provided by the last 3 rounds of BSP matchings, as later ones are more relevant, while argmin edges are kept permanently. In all our experiments $B=8$, as we observe that adding more does not improve convergence time.

\paragraph{Global optimality certificate} To check that an $\epsilon$-solution is the global optimum, we apply ``label-correcting'' updates \cite[Alg.~3]{thornton2023rethinking} in exact integer arithmetic, \ie we iteratively modify the obtained prices to saturate each dual constraint that is not satisfied (using our accelerated c-transform). This process terminates if and only if the assignment is optimal. In our experiments, all our solutions computed with $\epsilon=10^{-12}$ pass this test.

\subsection{Ablation study}
We provide a comprehensive ablation study in the supplementary material. We also study alternative solvers with our acceleration techniques. We show that each element of our method is decisive in either quality or speed. 

\subsection{Comparison with other solvers}
\def\rstTotal{25.6}
\def\rstBspCenter{86.52}
\def\rstBspPercent{27}
\def\rstBspSeconds{6.9}
\def\rstAuctionCenter{58.45}
\def\rstAuctionPercent{29}
\def\rstAuctionSeconds{7.5}
\def\rstCTransformCenter{21.93}
\def\rstCTransformPercent{44}
\def\rstCTransformSeconds{11.2}
\def\rstRight{22.00}
\def\rstTop{100}
\def\rstLabelX{32.00}
\def\rcvOptimum{50.00}
\def\rcvLeft{3.70}
\def\rcvRight{96.30}
\def\rcvFirstX{1}
\def\rcvLastX{11}
\def\rcvCurveLabelX{77.78}
\def\rcvPrimalLabelY{77.84}
\def\rcvDualLabelY{22.16}
\def\rcvOptimumLabelX{3.70}
\def\rcvWrapWidth{1.1000in}
\def\rcvStripLabelX{3.00}
\def\rcvStripPrimalY{62.00}
\def\rcvStripDualY{38.00}
\def\rcvLabelSize{\normalsize}
\def\rcvPrimalColor{1C71D8}
\def\rcvDualColor{C01C28}

\begin{figure}
    \begin{overpic}[width=0.9\linewidth]{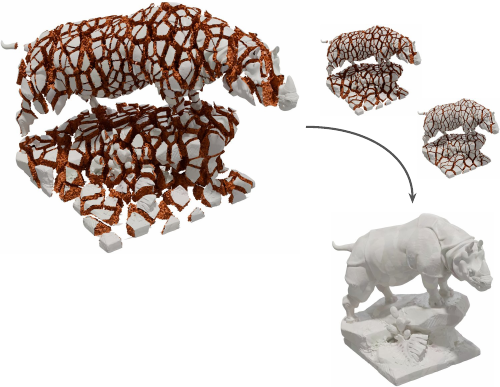}
    \put(65,2){$\source$}
    \put(1,30){$\nabla \Phi(\source)$}
    \put(70,43){$\opt$}
    \end{overpic}
    \caption{As validation, we compute an assignment between two 1M point clouds in a case where the optimum is known. In this example, the target is the image of an input point cloud by the gradient of a strictly convex function $\Phi$ (here, $\Phi(x)=\|x\|^2+\max_l (c_l\cdot x + b_l)$ where $c_l$ and $b_l$ are random). We reach the optimal map (the identity mapping: $x_i \mapsto \nabla \Phi(x_i)$) in 24\,s.}
    \centering
    \label{fig:shattered_rhino}
\end{figure}
\begin{table}[tbp]
    \centering
    \footnotesize
    \setlength{\tabcolsep}{2.5pt}
    \begin{tabular}{lrrrrrr}
\toprule
 & \multicolumn{2}{c}{$n = 10$k} & \multicolumn{2}{c}{$n = 100$k} & \multicolumn{2}{c}{$n = 1$M} \\
\cmidrule(lr){2-3}\cmidrule(lr){4-5}\cmidrule(lr){6-7}
Method & time & error & time & error & time & error \\
\midrule
Ours, $\epsilon = 10^{-3}$ & 0.069 & 1.8e-4 & 0.632 & 4.7e-4 & 10.1 & 7.5e-4 \\
BSP-OT~\cite{genest2025bspot} & 0.040 & 2.8e-2 & 0.323 & 1.6e-2 & 4.77 & 2.1e-2 \\
\midrule
Ours, $\epsilon = 10^{-12}$ & 0.096 & $\mathbf{0}$ & 1.29 & $\mathbf{0}$ & 23.9 & $\mathbf{0}$ \\
BSP-OT~\cite{genest2025bspot} & 0.062 & 1.2e-2 & 0.870 & 9.4e-3 & 16.9 & 8.7e-3 \\
\midrule
HALO~\cite{xia2026memory} & 6.69 & 1.1e-5 & 98.8 & 4.5e-5 & 868 & 2.0e-4 \\
HiRef~\cite{halmos2025hiref} & 15.3 & 2.4e-2 & 151 & 1.1e-2 & 1546 & 5.5e-3 \\
MultiScaleOT~\cite{schmitzer2016sparse} & 2.48 & $\mathbf{0}$ & 206 & $\mathbf{0}$ & \multicolumn{2}{c}{$>$\,11\,h} \\
\bottomrule
\end{tabular}

    \caption{Time and relative error of the returned assignment on random subsamples of the shattered rhino of \figref{fig:shattered_rhino}, whose optimal assignment is the identity. Times in seconds, errors relative to the optimal cost. BSP-OT builds as many BSP matchings as ours at the same precision. Note that HALO's output is not an assignment (only a very sparse, infeasible, coupling) and that, with HiRef, it ran on an A5000 GPU.}
    \label{tab:rhino_comparison}
\end{table}
We compare the quality and runtime with other techniques that are able to produce assignments (or very sparse couplings) that are either exact or approximate in quality.
To guarantee a reliable baseline, we build a test case where the optimum is known. More precisely, we compute the assignment between a point cloud $X$ and its image under the gradient of a strictly convex function $\target = \nabla \Phi(X)$. In this case, the optimal map is $\opt(x_i)=\nabla\Phi(x_i)$. This process is described in \figref{fig:shattered_rhino}. We report the result in \tabref{tab:rhino_comparison}.
Only BSP-OT \cite{genest2025bspot} is faster but significantly less accurate, while the other methods are orders of magnitude slower and still less accurate than ours.

\begin{wrapfigure}[8]{r}{\dimexpr\rcvWrapWidth+4pt-\columnsep\relax}
    \raggedleft
    \makebox[\linewidth][r]{\begin{overpic}[width=\rcvWrapWidth]{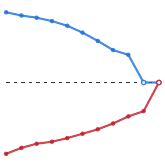}
    \put(\rcvCurveLabelX,\rcvPrimalLabelY){\makebox(0,0)[b]{\rcvLabelSize\textcolor[HTML]{\rcvPrimalColor}{primal}}}
    \put(\rcvCurveLabelX,\rcvDualLabelY){\makebox(0,0)[t]{\rcvLabelSize\textcolor[HTML]{\rcvDualColor}{dual}}}
    \put(\rcvOptimumLabelX,\rcvOptimum){\raisebox{2pt}{\makebox(0,0)[bl]{\rcvLabelSize$C(\opt)$}}}
    \end{overpic}}
\end{wrapfigure}
In particular, on a 1M point instance, the exact solver of \citet{schmitzer2016sparse} did not converge within 11 hours while we recover the optimal map in about 24 seconds. On instances where it converges, we find the same solutions.
We display in the inset the convergence of the primal and dual objectives that both reach the optimum in 11 rounds.

Similar comparisons can be found on more varied instances in \appref{sec:multi_instance}. In the supplementary material, we also compare time and quality in the estimation of the transport cost against scalable GPU Sinkhorn divergences \cite{feydy2019fast}. 

\subsection{Runtimes}
\begin{wrapfigure}[5]{r}{\dimexpr0.72in+4pt-\columnsep\relax}
    \raggedleft
    \makebox[\linewidth][r]{\begin{overpic}{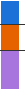}
    \put(\rstLabelX,\rstBspCenter){\makebox(0,0)[l]{\scriptsize BSP}}
    \put(\rstLabelX,\rstAuctionCenter){\makebox(0,0)[l]{\scriptsize auction}}
    \put(\rstLabelX,\rstCTransformCenter){\makebox(0,0)[l]{\scriptsize c-transform}}
    \end{overpic}\hspace{0.5in}}
\end{wrapfigure}
\begin{figure}
    \centering
    \includegraphics{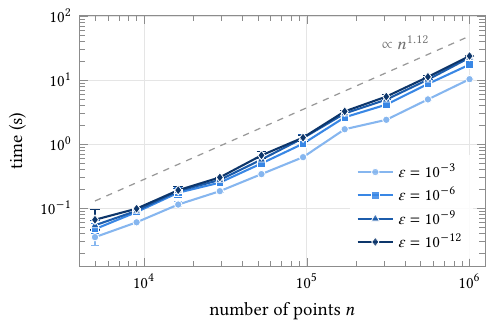}
    \caption{Time to certify a relative gap $(C(\match) - C(\bidual,\dual))/C(\bidual,\dual) \leq \epsilon$ on random subsamples of \figref{fig:shattered_rhino}, from $5$k to $1$M points. We observe a near-linear runtime of roughly $n^{1.1}$.}
    \label{fig:rhino_scaling}
\end{figure}

On the same model as \figref{fig:shattered_rhino}, for various subsamples, we observe a near-linear runtime of approximately $n^{1.1}$ as displayed in \figref{fig:rhino_scaling}. We display in the inset the share of runtimes of our algorithm on this instance between its steps. More time/precision comparisons are reported in \appref{sec:multi_instance}.

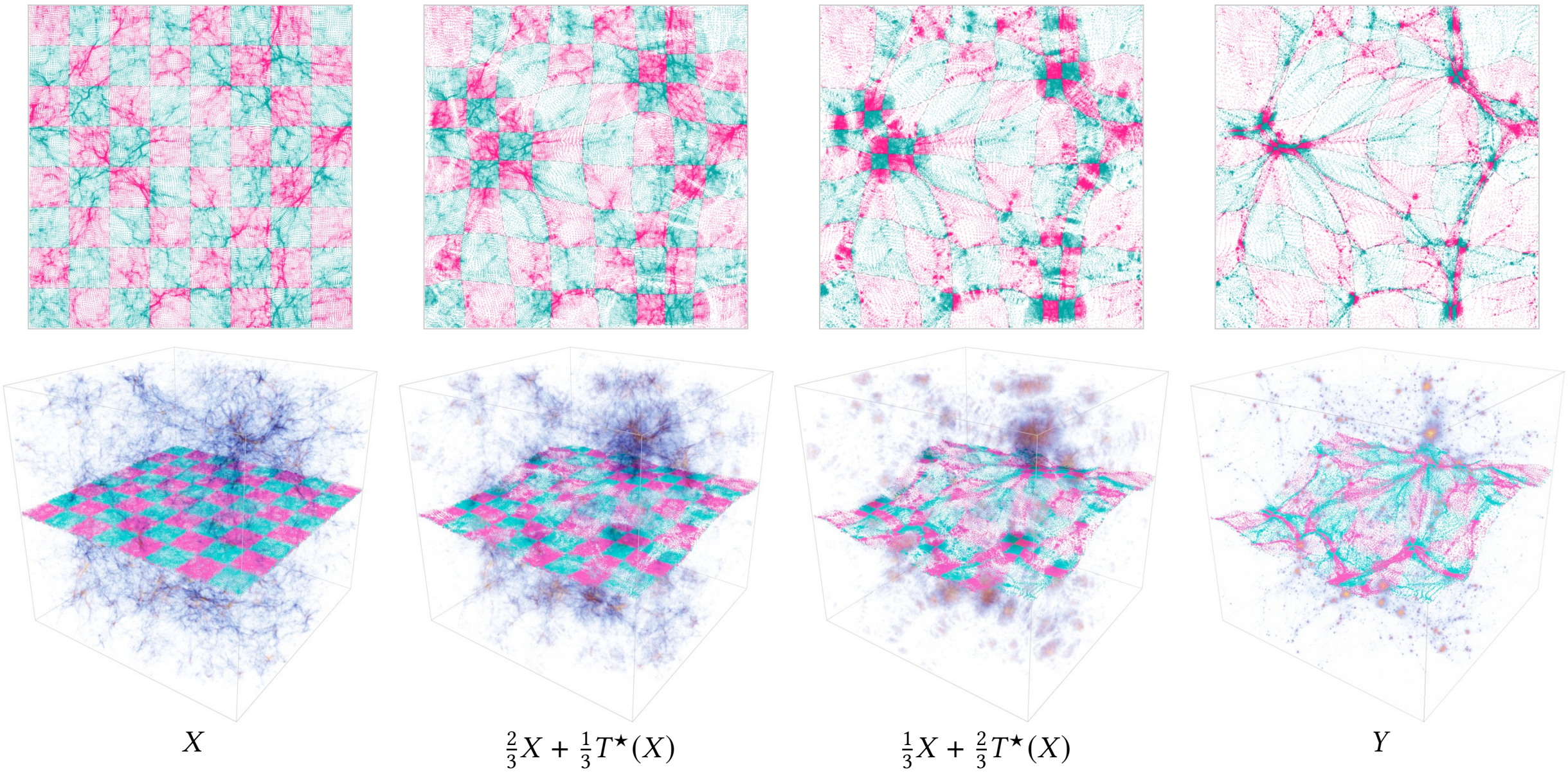
\begin{figure*}
    \centering
    \begin{overpic}[width=0.9\linewidth]{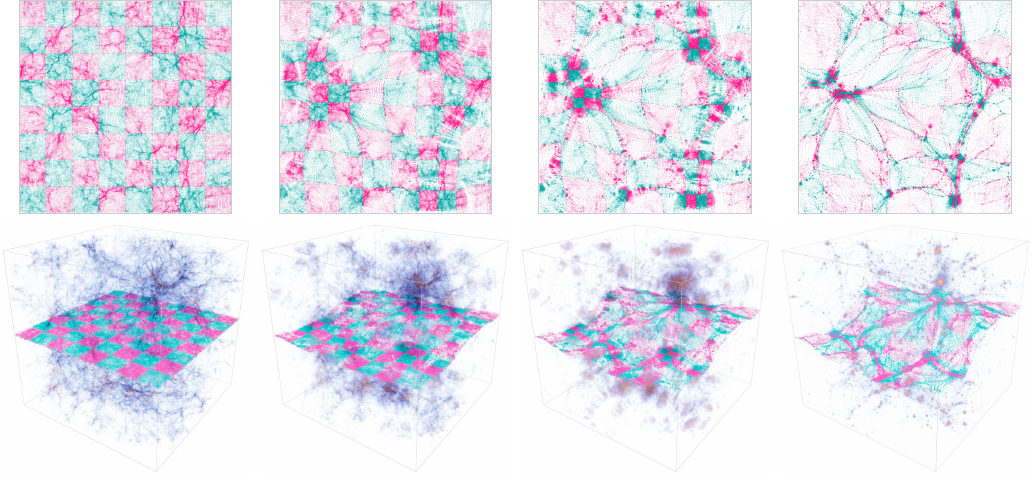}
    \put(12.17,2.1){\makebox(0,0)[t]{ $\source$}}
    \put(37.39,2.1){\makebox(0,0)[t]{ $\frac{2}{3}\source + \frac{1}{3}\opt(\source)$}}
    \put(62.61,2.1){\makebox(0,0)[t]{ $\frac{1}{3}\source + \frac{2}{3}\opt(\source)$}}
    \put(87.83,2.1){\makebox(0,0)[t]{ $\target$}}
    \end{overpic}
    \caption{We demonstrate that our method scales even to extremely large and difficult instances by reaching the optimal assignment between two very clustered $256^3$ ($\approx 16.7$M) instances \cite{villaescusa2021camels} in 43\,min. We also show the evolution of a slice of particles (projection on top row). The quality of the mapping can be seen as the checker frontiers remain sharp. On a less clustered instance of the same size, we reach the optimum in 18\,min.\label{fig:teaser3d}}
\end{figure*}

\subsection{Very large instances}
We match two clouds of $256^3 \approx 16.7$M particles coming from large-scale N-body simulations \cite{villaescusa2021camels}, illustrated in \figref{fig:teaser3d}. Our solver reaches the global optimum in 43\,min (24 rounds, 20\,GB of memory). Note that at this scale, the points do not fit in cache and, as discussed in \secref{sec:limits}, this is a hard case for bijective OT as the target points are extremely clustered (on a less clustered instance, the run takes 18\,min). The solver of \citet{schmitzer2016sparse} goes out of memory very quickly because of clustering.

\subsection{Other costs}

Except for the dedicated bound used to optimize the c-transform, described in \appref{sec:c_transform_bounds}, nothing in our algorithm is specific to the squared distance cost.
We show in the supplementary material that our algorithm still reaches arbitrary precision on other convex costs, but several times slower than with the quadratic cost, for which our dedicated bound applies.

\section{Applications}
\label{sec:applications}

\subsection{Collision-free motion planning}

\newcommand{\minspace}{\Delta_\text{min}}

Given a sequence of drone configurations, exact quadratic optimal transport can be used to assign each drone to its position in the next pose, {with collision-free trajectories} \cite{turpin2014capt}.
A standard fact in OT is that two particles following an optimal map will not collide \cite{villani2008optimal}.

\sbox{\insetbox}{\begin{overpic}{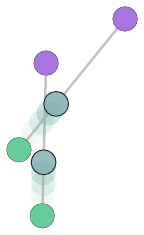}
\end{overpic}}
\begin{wrapfigure}[\numexpr\dimexpr\ht\insetbox\relax/\dimexpr\baselineskip\relax\relax]{r}{\dimexpr\wd\insetbox+4pt-\columnsep\relax}
    \vspace{-7pt}
    \raggedleft
    \makebox[\linewidth][r]{\usebox{\insetbox}}
\end{wrapfigure}
\leavevmode\citet{turpin2014capt} prove that this property also holds in the more realistic case of non-zero radius particles.
Indeed, for any $\minspace > 0$, if $\Delta_\source > \minspace$ and $\Delta_\target > \minspace$, where $\Delta_S$ is the minimum spacing between two particles of $S$, then the trajectories $x_i(t) \defeq (1-t)\,x_i + t\,\opt(x_i)$ satisfy, for all $i \neq j$:
$$
\displaywidth=\dimexpr\displaywidth-\wd\insetbox-4pt\relax
\min_{t\in [0,1]}\|x_i(t) - x_j(t)\|  \;>\; \minspace \frac1{\sqrt{2}}.
$$
{As} displayed in the inset, while trajectories may intersect, particles of radius $r$ never collide as soon as $\minspace > 2\sqrt{2}\,r$.
In this setting, bijectivity is required by design and optimality is critical. In \figref{fig:drone_show} and in the supplementary video, we demonstrate that approximate mappings fail to avoid collisions (\eg for the same compute time, more than half the particles displaced by BSP-OT collide). 

\def\dsOursCrashed{0}
\def\dsBspotCrashed{69\,032}
\def\dsBspotCrashedPercent{35}
\def\dsDrones{200\,000}
\def\dsOursSolveSeconds{16.4}
\def\dsBspotSolveSeconds{15.8}
\def\dsTop{75.56}
\def\dsOursBottom{38.38}
\def\dsBspotTop{37.18}

\begin{figure}
    \centering
    \begin{overpic}[width=0.85\linewidth]{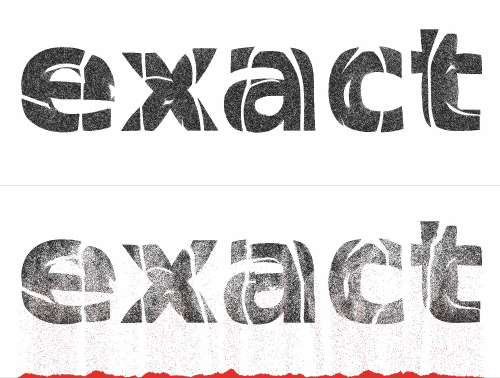}
    \put(1,\dsTop){\makebox(0,0)[lt]{\footnotesize\tikz[baseline=0.17em]{\fill[black!80, rounded corners=1pt] (0,0) rectangle (1.3em,0.9em); \fill[white] (0.5em,0.24em) -- (0.5em,0.66em) -- (0.88em,0.45em) -- cycle;}\hspace{0.35em}\bfseries Ours}}
    \put(99,\dsTop){\makebox(0,0)[rt]{\footnotesize\textcolor[HTML]{2A9D4B}{\dsOursCrashed\ crashed}}}
    \put(1,\dsBspotTop){\makebox(0,0)[lt]{\footnotesize\bfseries BSP-OT \normalfont\scriptsize same time}}
    \put(99,\dsBspotTop){\makebox(0,0)[rt]{\footnotesize\textcolor[HTML]{E0322B}{\dsBspotCrashed\ crashed}}}
    \end{overpic}
    \caption{As displayed in the video we provide in the supplementary material, we simulate the transport of 200k particles of non-zero radius between several shapes. The particles fall if they collide. As our assignments are exact, none of them do, while the trajectories given by BSP-OT with the same compute time ($\approx 4$\,s per matching) cause 62\% of the particles to collide over the entire run.}
    \label{fig:drone_show}
\end{figure}
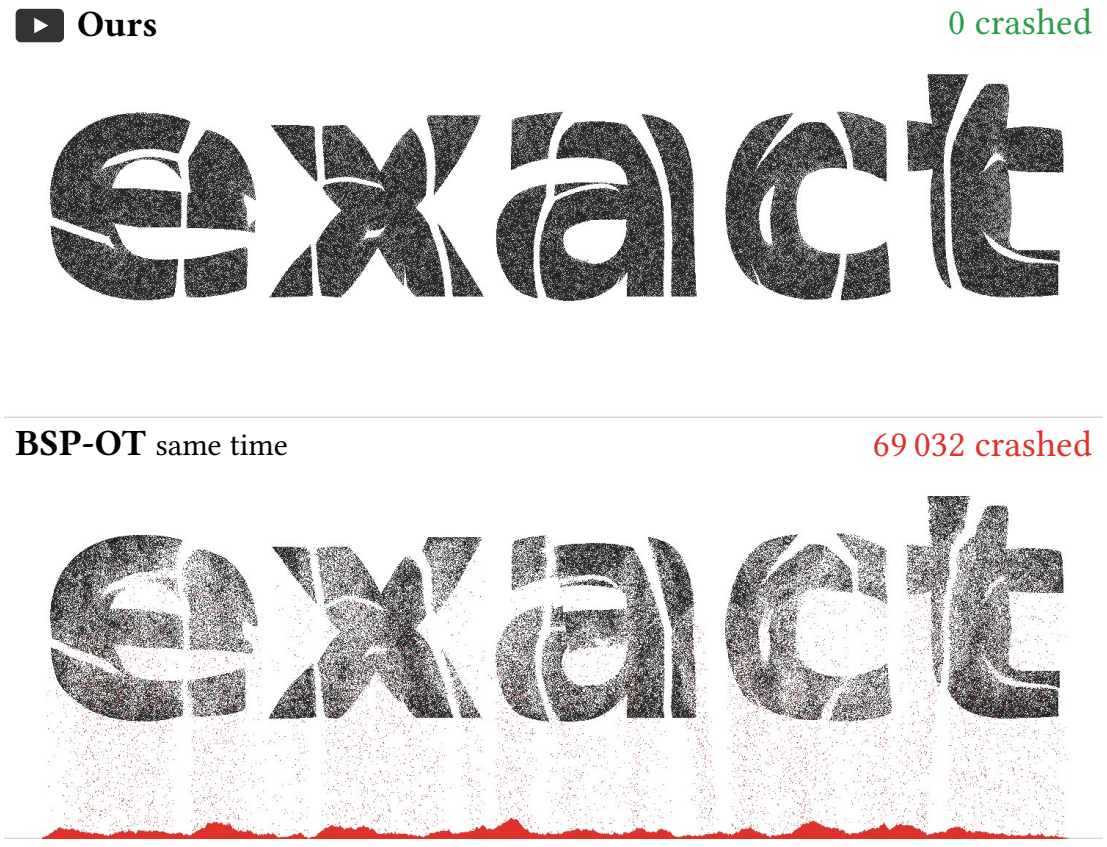

\subsection{Partial color uniformization}

Color transfer is one of the earliest applications of optimal transport in graphics \cite{morovic2003accurate,bonneel2015sliced}. Each pixel of an image is treated as a point in a 3D color space and transported toward a target color distribution. 

We consider the task of uniformizing the colors of an image, a 3D analogue of histogram equalization. Instead of forcing the colors to completely cover the color space, partial OT lets the colors choose a subset closer to the original palette. 

To the best of our knowledge, only BSP-OT \cite{genest2025bspot} provides a scalable method to compute injective assignments. We show in \figref{fig:color_uniformization} that, for the same compute time, the 2\% relative error of BSP-OT yields visible grain on the image, while our method yields a smooth result (with $\epsilon=10^{-6}$).

\newcommand{\colorpanel}[1]{\fcolorbox{black!20}{white}{\includegraphics[width=0.322\linewidth]{figures/partial_color_transfer/1980.288_from_uniform_lab_#1.jpg}}}
\newcommand{\colorcrop}[1]{\fcolorbox{black!20}{white}{\includegraphics[width=0.322\linewidth]{figures/partial_color_transfer/1980.288_from_uniform_lab_#1_face_crop.png}}}
\begin{figure}
  \centering
  \setlength{\fboxsep}{0pt}%
  \setlength{\fboxrule}{0.5pt}%
  \setlength{\tabcolsep}{1pt}%
  \begin{tabular}{@{}ccc@{}}
    \small Source & \small Ours & \small BSP-OT \\
    \colorpanel{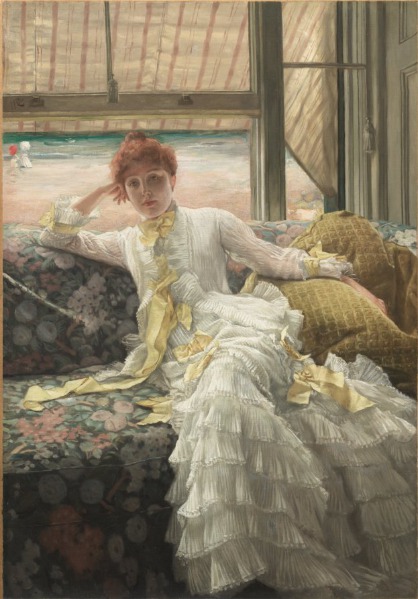} & \colorpanel{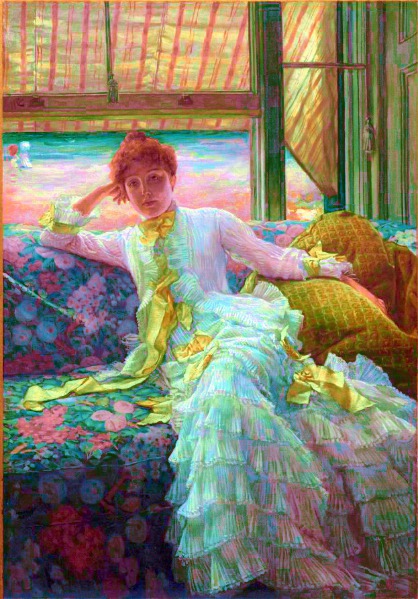} & \colorpanel{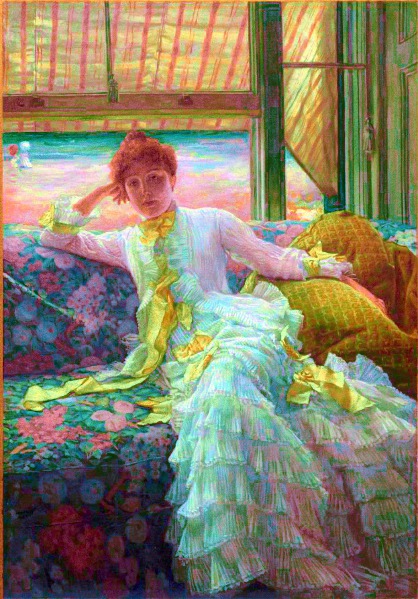} \\
    \colorcrop{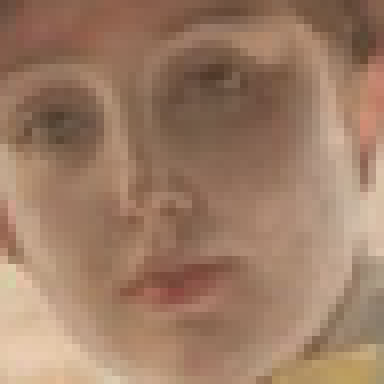} & \colorcrop{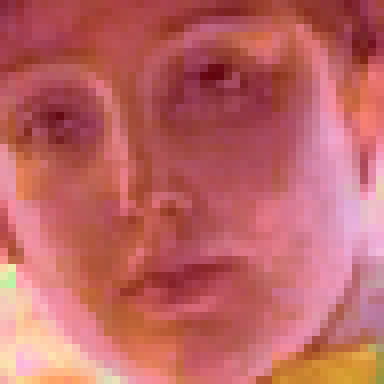} & \colorcrop{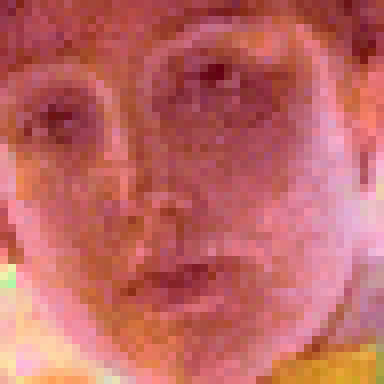}
  \end{tabular}
  \caption{Partial color uniformization: the 250k pixel colors of a painting (James Tissot, \emph{Seaside}, 1878) are injectively assigned to 500k colors sampled uniformly in the sRGB gamut in CIELAB, with the squared Euclidean cost. Our solution uses $\epsilon = 10^{-6}$, in 34\,s. Given the same time (816 plans), BSP-OT costs 2.0\% more, and still 1.0\% more with 1280 plans (54\,s). Its imperfect result is visible as grain. Bottom: close-up on the face.}
  \label{fig:color_uniformization}
\end{figure}

\subsection{Persistence diagram matching}
\begin{figure*}
    \centering
    \includegraphics{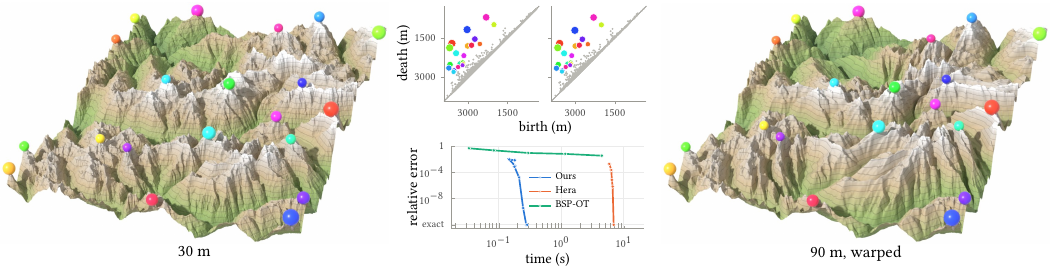}
    \caption{Persistence diagram matching on the Vanoise massif (French Alps, Copernicus DEM \cite{copernicusdem}). Left: the terrain at 30\,m resolution. Right: the same region at 90\,m, deformed by a smooth random warp that keeps its border fixed.
Top center: their superlevel-set persistence diagrams, of 9\,974 and 1\,528 points.
The 20 most prominent peaks of each terrain are colored by the exact matching computed by our solver (matched peaks have the same color).
Bottom center: relative error of the matching cost (squared Euclidean) against time.
Our solver reaches the exact matching in 0.28\,s, against 6.9\,s for Hera \cite{jea_hera}, while BSP-OT is still 3.6\% above the optimum after 1024 plans (4.5\,s). On larger diagrams (17\,764 and 23\,385 points, two $2048^2$ crops of 30\,m terrains), our solver is $166\times$ faster than Hera on a single thread (1.2\,s against 196\,s).}
    \label{fig:terrain_matching}
\end{figure*}

\paragraph{Persistence diagrams}

Persistence diagrams are among the core tools of the field of Topological Data Analysis (TDA).
They represent the evolution of topological features along a ``time''-dependent process. As an illustration, let us consider the case of the superlevel-set filtration used in \figref{fig:terrain_matching}.

\def\slfLevelZero{94.50}
\def\slfLevelOne{65.00}
\def\slfLevelTwo{35.50}
\def\slfLevelThree{6.00}
\def\slfArrowTop{100.00}
\def\slfArrowLength{15.00}

\sbox{\insetbox}{\begin{overpic}{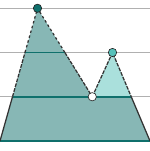}
    \put(-5,\slfArrowTop){\vector(0,-1){\slfArrowLength}}
    \put(102,\slfLevelZero){\makebox(0,0)[l]{\scriptsize $t_0$}}
    \put(102,\slfLevelOne){\makebox(0,0)[l]{\scriptsize $t_1$}}
    \put(102,\slfLevelTwo){\makebox(0,0)[l]{\scriptsize $t_2$}}
    \put(102,\slfLevelThree){\makebox(0,0)[l]{\scriptsize $t_3$}}
\end{overpic}}
\begin{wrapfigure}[\numexpr\dimexpr\ht\insetbox\relax/\dimexpr\baselineskip\relax\relax]{r}{\dimexpr\wd\insetbox+20pt-\columnsep\relax}
    \raggedleft
    \makebox[\linewidth][r]{\usebox{\insetbox}\hspace{10pt}}
\end{wrapfigure}
Consider the height field $h : \R^2 \rightarrow \R$ displayed in the inset. By tracking the connected components of $\{h > t\}, \forall t\in\R$, one can identify the two peaks by noting that the first one appears when $t=t_0$, then the second one at $t=t_1$ that is then absorbed at $t=t_2$, as it joins an older component. Hence, the points $(t_0,t_3)$ and $(t_1,t_2)$ respectively encode the first and second peaks. Such a collection of 2D points representing topological events is the persistence diagram of $h$ for this filtration.

\paragraph{OT between persistence diagrams}
Optimal transport is used extensively in TDA as it defines a meaningful distance between persistence diagrams \cite{cohen2005stability}. However, as each point is associated with a label, points cannot be split.

\sbox{\insetbox}{\begin{overpic}{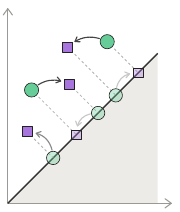}
    \put(76,-3){\scriptsize birth}
    \put(-3,74){\rotatebox{90}{\scriptsize death}}
\end{overpic}}
\needspace{\dimexpr\ht\insetbox+\baselineskip\relax}
\begin{wrapfigure}[\numexpr\dimexpr\ht\insetbox\relax/\dimexpr\baselineskip\relax+1\relax]{r}{\dimexpr\wd\insetbox+8pt-\columnsep\relax}
    \raggedleft
    \makebox[\linewidth][r]{\usebox{\insetbox}}
\end{wrapfigure}
As displayed in the inset, one can retrieve one-to-one mappings between two diagrams of possibly different sizes $D_1,D_2$, by computing OT between $D_1\cup \Pi_\Delta D_2$ and $D_2\cup \Pi_\Delta D_1$, where $\Pi_\Delta$ is the orthogonal projection on the diagonal $(t,t)$.
The cost used for the matching can be any Euclidean distance except between two points on the diagonal where the cost is zero. Intuitively, a point matched to its duplicate on the diagonal is considered topological noise.

Our algorithm extends to this setting simply by specifying to the auction that mapping to the diagonal is always an option. We show in \figref{fig:terrain_matching} that our solver is two orders of magnitude faster, on large instances, than the state-of-the-art auction-based Hera \cite{jea_hera}, while also being arbitrarily accurate.

\section{Limitations}
\label{sec:limits}

\paragraph{Clustering}
We inherit the known limitations of the auction algorithm. Indeed, when points in $X$ or $Y$ are overlapping or extremely clustered, the auction can only increase the prices by roughly $\varepsilon$ between coincident points, leading to larger runtimes (while we still reach the target precision). For instance, computing the optimal map between the colors of two paintings of $10^5$ pixels takes 4.3\,s to optimality once each pixel is jittered within its quantization cell, but 25\,s on the raw 8-bit colors, where the pixels collapse onto a third as many distinct points (but takes the same time at lower precision). Extreme clustering also saturates the efficiency of the kd-tree used in the c-transform. We provide a study of the effect of clustering on runtime in the supplementary material.

Interpreted as discrete measures, points that overlap become a single atom with a larger mass, \ie the problem becomes non-uniform. While BSP matchings are defined for non-uniform measures \cite{genest2025bspot} and the auction can be extended to this setting \cite{bertsekas1989auction}, we found that the union of the supports of the BSP matchings is too dense for the sparse auction to be efficient.

\paragraph{Approximations might help}
Finally, we also found that exact optimal transport may not be beneficial when OT is used as a black-box in non-convex pipelines. Indeed, either the noise of random methods may help to escape local minima, for instance in rigid partial registration \cite{bonneel2019spot}, or the smoothness induced by entropic regularization improves the regularity of the matchings between surfaces \cite{brifault2025efficient,houry2026gromov}.

\section{Conclusion}

While projection-based random assignments are extremely fast, they fail to provide a guarantee on the quality of their output. On the other hand, dual-based methods, like the auction literature, are arbitrarily accurate at the cost of prohibitive runtimes. In this paper, we show that combining them yields the best of both worlds.

Despite its simplicity, we believe this method to be a significant step for computational optimal transport as we are able to reach the global minimum of the assignment problem at a scale and speed never achieved before, to the best of our knowledge. We recall that the state-of-the-art exact solver of \citet{schmitzer2016sparse} does not converge on one million points and when it does, on smaller instances, our method is two orders of magnitude faster.

As discussed in \secref{sec:limits}, extending this technique efficiently to the non-uniform setting is still an open question. A possible solution would be to reduce the problem to an assignment problem using low-rank optimal transport \cite{scetbon2022low}.

\begin{acks}
The rhino sculpture is a scan from Three D Scans (\url{https://threedscans.com}). The bunny and the armadillo come from the Stanford 3D Scanning Repository of the Stanford Computer Graphics Laboratory (\url{https://graphics.stanford.edu/data/3Dscanrep}). The paintings come from the Open Access collection of the Cleveland Museum of Art, released under CC0: \emph{Seaside (July: Specimen of a Portrait)} by James Tissot (1878), \emph{Nathaniel Hurd} by John Singleton Copley (c.~1765) and \emph{Mary Ward Betts} by Henry Inman (1830s). The terrains were produced using Copernicus WorldDEM-30 and WorldDEM-90 \copyright~DLR e.V. 2010--2014 and \copyright~Airbus Defence and Space GmbH 2014--2018, provided under COPERNICUS by the European Union and ESA, all rights reserved. The N-body simulations come from the CAMELS project \cite{villaescusa2021camels}.
\end{acks}

\bibliographystyle{ACM-Reference-Format}
\bibliography{references}


\begin{thebibliography}{55}

%%% the Web address.

\ifx \showCODEN    \undefined \def \showCODEN     #1{\unskip}     \fi
\ifx \showDOI      \undefined \def \showDOI       #1{#1}\fi
\ifx \showISBNx    \undefined \def \showISBNx     #1{\unskip}     \fi
\ifx \showISBNxiii \undefined \def \showISBNxiii  #1{\unskip}     \fi
\ifx \showISSN     \undefined \def \showISSN      #1{\unskip}     \fi
\ifx \showLCCN     \undefined \def \showLCCN      #1{\unskip}     \fi
\ifx \shownote     \undefined \def \shownote      #1{#1}          \fi
\ifx \showarticletitle \undefined \def \showarticletitle #1{#1}   \fi
\ifx \showURL      \undefined \def \showURL       {\relax}        \fi
% invisible to TeX
\providecommand\bibfield[2]{#2}
\providecommand\bibinfo[2]{#2}
\providecommand\natexlab[1]{#1}
\providecommand\showeprint[2][]{arXiv:#2}

\bibitem[Agarwal et~al\mbox{.}(2022)]%
        {agarwal2022deterministic}
\bibfield{author}{\bibinfo{person}{Pankaj~K. Agarwal},
  \bibinfo{person}{Hsien-Chih Chang}, \bibinfo{person}{Sharath Raghvendra},
  {and} \bibinfo{person}{Allen Xiao}.} \bibinfo{year}{2022}\natexlab{}.
\newblock \showarticletitle{Deterministic, near-linear
  $\varepsilon$-approximation algorithm for geometric bipartite matching}. In
  \bibinfo{booktitle}{\emph{Proceedings of the 54th Annual ACM Symposium on
  Theory of Computing (STOC)}}. \bibinfo{pages}{1052--1065}.
\newblock
\urldef\tempurl%
\url{https://doi.org/10.1145/3519935.3519977}
\showDOI{\tempurl}


\bibitem[Altschuler et~al\mbox{.}(2017)]%
        {altschuler2017near}
\bibfield{author}{\bibinfo{person}{Jason Altschuler}, \bibinfo{person}{Jonathan
  Niles-Weed}, {and} \bibinfo{person}{Philippe Rigollet}.}
  \bibinfo{year}{2017}\natexlab{}.
\newblock \showarticletitle{Near-linear time approximation algorithms for
  optimal transport via {S}inkhorn iteration}. In
  \bibinfo{booktitle}{\emph{Advances in Neural Information Processing
  Systems}}, Vol.~\bibinfo{volume}{30}.
\newblock


\bibitem[Aurenhammer(1987)]%
        {aurenhammer1987power}
\bibfield{author}{\bibinfo{person}{Franz Aurenhammer}.}
  \bibinfo{year}{1987}\natexlab{}.
\newblock \showarticletitle{Power diagrams: properties, algorithms and
  applications}.
\newblock \bibinfo{journal}{\emph{SIAM J. Comput.}} \bibinfo{volume}{16},
  \bibinfo{number}{1} (\bibinfo{year}{1987}), \bibinfo{pages}{78--96}.
\newblock


\bibitem[Aurenhammer et~al\mbox{.}(1998)]%
        {aurenhammer1998minkowski}
\bibfield{author}{\bibinfo{person}{Franz Aurenhammer},
  \bibinfo{person}{Friedrich Hoffmann}, {and} \bibinfo{person}{Boris Aronov}.}
  \bibinfo{year}{1998}\natexlab{}.
\newblock \showarticletitle{Minkowski-type theorems and least-squares
  clustering}.
\newblock \bibinfo{journal}{\emph{Algorithmica}} \bibinfo{volume}{20},
  \bibinfo{number}{1} (\bibinfo{year}{1998}), \bibinfo{pages}{61--76}.
\newblock


\bibitem[Bertsekas(1988)]%
        {bertsekas1988auction}
\bibfield{author}{\bibinfo{person}{Dimitri~P. Bertsekas}.}
  \bibinfo{year}{1988}\natexlab{}.
\newblock \showarticletitle{The auction algorithm: A distributed relaxation
  method for the assignment problem}.
\newblock \bibinfo{journal}{\emph{Annals of Operations Research}}
  \bibinfo{volume}{14}, \bibinfo{number}{1} (\bibinfo{year}{1988}),
  \bibinfo{pages}{105--123}.
\newblock


\bibitem[Bertsekas(1990)]%
        {bertsekas1990auction}
\bibfield{author}{\bibinfo{person}{Dimitri~P Bertsekas}.}
  \bibinfo{year}{1990}\natexlab{}.
\newblock \showarticletitle{The auction algorithm for assignment and other
  network flow problems: A tutorial}.
\newblock \bibinfo{journal}{\emph{Interfaces}} \bibinfo{volume}{20},
  \bibinfo{number}{4} (\bibinfo{year}{1990}), \bibinfo{pages}{133--149}.
\newblock


\bibitem[Bertsekas and Castanon(1989)]%
        {bertsekas1989auction}
\bibfield{author}{\bibinfo{person}{Dimitri~P Bertsekas} {and}
  \bibinfo{person}{David~A Castanon}.} \bibinfo{year}{1989}\natexlab{}.
\newblock \showarticletitle{The auction algorithm for the transportation
  problem}.
\newblock \bibinfo{journal}{\emph{Annals of Operations Research}}
  \bibinfo{volume}{20}, \bibinfo{number}{1} (\bibinfo{year}{1989}),
  \bibinfo{pages}{67--96}.
\newblock


\bibitem[Bertsekas and Castanon(1991)]%
        {bertsekas1991parallel}
\bibfield{author}{\bibinfo{person}{Dimitri~P Bertsekas} {and}
  \bibinfo{person}{David~A Castanon}.} \bibinfo{year}{1991}\natexlab{}.
\newblock \showarticletitle{Parallel synchronous and asynchronous
  implementations of the auction algorithm}.
\newblock \bibinfo{journal}{\emph{Parallel Comput.}} \bibinfo{volume}{17},
  \bibinfo{number}{6-7} (\bibinfo{year}{1991}), \bibinfo{pages}{707--732}.
\newblock


\bibitem[Bertsekas et~al\mbox{.}(1993)]%
        {bertsekas1993reverse}
\bibfield{author}{\bibinfo{person}{Dimitri~P Bertsekas},
  \bibinfo{person}{David~A Castanon}, {and} \bibinfo{person}{Haralampos
  Tsaknakis}.} \bibinfo{year}{1993}\natexlab{}.
\newblock \showarticletitle{Reverse auction and the solution of inequality
  constrained assignment problems}.
\newblock \bibinfo{journal}{\emph{SIAM Journal on Optimization}}
  \bibinfo{volume}{3}, \bibinfo{number}{2} (\bibinfo{year}{1993}),
  \bibinfo{pages}{268--297}.
\newblock


\bibitem[Bertsekas and Eckstein(1988)]%
        {bertsekas1988dual}
\bibfield{author}{\bibinfo{person}{Dimitri~P. Bertsekas} {and}
  \bibinfo{person}{Jonathan Eckstein}.} \bibinfo{year}{1988}\natexlab{}.
\newblock \showarticletitle{Dual coordinate step methods for linear network
  flow problems}.
\newblock \bibinfo{journal}{\emph{Mathematical Programming}}
  \bibinfo{volume}{42}, \bibinfo{number}{1--3} (\bibinfo{year}{1988}),
  \bibinfo{pages}{203--243}.
\newblock


\bibitem[Bonneel and Coeurjolly(2019)]%
        {bonneel2019spot}
\bibfield{author}{\bibinfo{person}{Nicolas Bonneel} {and}
  \bibinfo{person}{David Coeurjolly}.} \bibinfo{year}{2019}\natexlab{}.
\newblock \showarticletitle{{SPOT}: Sliced partial optimal transport}.
\newblock \bibinfo{journal}{\emph{ACM Transactions on Graphics (TOG)}}
  \bibinfo{volume}{38}, \bibinfo{number}{4} (\bibinfo{year}{2019}),
  \bibinfo{pages}{1--13}.
\newblock


\bibitem[Bonneel and Digne(2023)]%
        {bonneel2023survey}
\bibfield{author}{\bibinfo{person}{Nicolas Bonneel} {and}
  \bibinfo{person}{Julie Digne}.} \bibinfo{year}{2023}\natexlab{}.
\newblock \showarticletitle{A survey of optimal transport for computer graphics
  and computer vision}.
\newblock \bibinfo{journal}{\emph{Computer Graphics Forum}}
  \bibinfo{volume}{42}, \bibinfo{number}{2} (\bibinfo{year}{2023}),
  \bibinfo{pages}{439--460}.
\newblock


\bibitem[Bonneel et~al\mbox{.}(2015)]%
        {bonneel2015sliced}
\bibfield{author}{\bibinfo{person}{Nicolas Bonneel}, \bibinfo{person}{Julien
  Rabin}, \bibinfo{person}{Gabriel Peyr{\'e}}, {and} \bibinfo{person}{Hanspeter
  Pfister}.} \bibinfo{year}{2015}\natexlab{}.
\newblock \showarticletitle{Sliced and {R}adon {W}asserstein barycenters of
  measures}.
\newblock \bibinfo{journal}{\emph{Journal of Mathematical Imaging and Vision}}
  \bibinfo{volume}{51} (\bibinfo{year}{2015}), \bibinfo{pages}{22--45}.
\newblock


\bibitem[Brifault et~al\mbox{.}(2025)]%
        {brifault2025efficient}
\bibfield{author}{\bibinfo{person}{Lucas Brifault}, \bibinfo{person}{David
  Cohen-Steiner}, {and} \bibinfo{person}{Mathieu Desbrun}.}
  \bibinfo{year}{2025}\natexlab{}.
\newblock \showarticletitle{Efficient and Scalable Spatial Regularization of
  Optimal Transport}. In \bibinfo{booktitle}{\emph{Proceedings of the SIGGRAPH
  Asia 2025 Conference Papers}}. \bibinfo{pages}{1--10}.
\newblock


\bibitem[Cohen-Steiner et~al\mbox{.}(2005)]%
        {cohen2005stability}
\bibfield{author}{\bibinfo{person}{David Cohen-Steiner},
  \bibinfo{person}{Herbert Edelsbrunner}, {and} \bibinfo{person}{John Harer}.}
  \bibinfo{year}{2005}\natexlab{}.
\newblock \showarticletitle{Stability of persistence diagrams}. In
  \bibinfo{booktitle}{\emph{Proceedings of the Twenty-First Annual Symposium on
  Computational Geometry}}. \bibinfo{pages}{263--271}.
\newblock


\bibitem[Cuturi(2013)]%
        {cuturi2013sinkhorn}
\bibfield{author}{\bibinfo{person}{Marco Cuturi}.}
  \bibinfo{year}{2013}\natexlab{}.
\newblock \showarticletitle{Sinkhorn distances: Lightspeed computation of
  optimal transport}.
\newblock \bibinfo{journal}{\emph{Advances in Neural Information Processing
  Systems}}  \bibinfo{volume}{26} (\bibinfo{year}{2013}).
\newblock


\bibitem[Desaulniers et~al\mbox{.}(2005)]%
        {desaulniers2005column}
\bibfield{editor}{\bibinfo{person}{Guy Desaulniers}, \bibinfo{person}{Jacques
  Desrosiers}, {and} \bibinfo{person}{Marius~M. Solomon}} (Eds.).
  \bibinfo{year}{2005}\natexlab{}.
\newblock \bibinfo{booktitle}{\emph{Column Generation}}.
\newblock \bibinfo{publisher}{Springer}.
\newblock


\bibitem[{European Space Agency}(2022)]%
        {copernicusdem}
\bibfield{author}{\bibinfo{person}{{European Space Agency}}.}
  \bibinfo{year}{2022}\natexlab{}.
\newblock \bibinfo{title}{Copernicus {DEM}: Copernicus Global Digital Elevation
  Model ({GLO-30} and {GLO-90})}.
\newblock
\newblock
\urldef\tempurl%
\url{https://doi.org/10.5270/ESA-c5d3d65}
\showDOI{\tempurl}
\newblock
\shownote{Accessed from the AWS Open Data registry,
  \url{https://registry.opendata.aws/copernicus-dem}}.


\bibitem[Feydy et~al\mbox{.}(2019)]%
        {feydy2019fast}
\bibfield{author}{\bibinfo{person}{Jean Feydy}, \bibinfo{person}{Pierre
  Roussillon}, \bibinfo{person}{Alain Trouv{\'e}}, {and}
  \bibinfo{person}{Pietro Gori}.} \bibinfo{year}{2019}\natexlab{}.
\newblock \showarticletitle{Fast and scalable optimal transport for brain
  tractograms}. In \bibinfo{booktitle}{\emph{Medical Image Computing and
  Computer Assisted Intervention (MICCAI)}}. \bibinfo{publisher}{Springer},
  \bibinfo{pages}{636--644}.
\newblock


\bibitem[Fukunaga and Narendra(1975)]%
        {fukunaga1975branch}
\bibfield{author}{\bibinfo{person}{Keinosuke Fukunaga} {and}
  \bibinfo{person}{Patrenahalli~M. Narendra}.} \bibinfo{year}{1975}\natexlab{}.
\newblock \showarticletitle{A branch and bound algorithm for computing
  k-nearest neighbors}.
\newblock \bibinfo{journal}{\emph{IEEE Trans. Comput.}} \bibinfo{volume}{C-24},
  \bibinfo{number}{7} (\bibinfo{year}{1975}), \bibinfo{pages}{750--753}.
\newblock


\bibitem[Gabow and Tarjan(1989)]%
        {gabow1989faster}
\bibfield{author}{\bibinfo{person}{Harold~N. Gabow} {and}
  \bibinfo{person}{Robert~E. Tarjan}.} \bibinfo{year}{1989}\natexlab{}.
\newblock \showarticletitle{Faster scaling algorithms for network problems}.
\newblock \bibinfo{journal}{\emph{SIAM J. Comput.}} \bibinfo{volume}{18},
  \bibinfo{number}{5} (\bibinfo{year}{1989}), \bibinfo{pages}{1013--1036}.
\newblock


\bibitem[Gattani et~al\mbox{.}(2023)]%
        {gattani2023robust}
\bibfield{author}{\bibinfo{person}{Akshaykumar Gattani},
  \bibinfo{person}{Sharath Raghvendra}, {and} \bibinfo{person}{Pouyan
  Shirzadian}.} \bibinfo{year}{2023}\natexlab{}.
\newblock \showarticletitle{A robust exact algorithm for the {E}uclidean
  bipartite matching problem}.
\newblock \bibinfo{journal}{\emph{Advances in Neural Information Processing
  Systems}}  \bibinfo{volume}{36} (\bibinfo{year}{2023}),
  \bibinfo{pages}{51706--51718}.
\newblock


\bibitem[Genest et~al\mbox{.}(2025)]%
        {genest2025bspot}
\bibfield{author}{\bibinfo{person}{Baptiste Genest}, \bibinfo{person}{Nicolas
  Bonneel}, \bibinfo{person}{Vincent Nivoliers}, {and} \bibinfo{person}{David
  Coeurjolly}.} \bibinfo{year}{2025}\natexlab{}.
\newblock \showarticletitle{{BSP-OT}: Sparse transport plans between discrete
  measures in loglinear time}.
\newblock \bibinfo{journal}{\emph{ACM Transactions on Graphics}}
  \bibinfo{volume}{44}, \bibinfo{number}{6} (\bibinfo{year}{2025}).
\newblock
\urldef\tempurl%
\url{https://doi.org/10.1145/3763281}
\showDOI{\tempurl}


\bibitem[Gerber and Maggioni(2017)]%
        {gerber2017multiscale}
\bibfield{author}{\bibinfo{person}{Samuel Gerber} {and} \bibinfo{person}{Mauro
  Maggioni}.} \bibinfo{year}{2017}\natexlab{}.
\newblock \showarticletitle{Multiscale strategies for computing optimal
  transport}.
\newblock \bibinfo{journal}{\emph{Journal of Machine Learning Research}}
  \bibinfo{volume}{18}, \bibinfo{number}{72} (\bibinfo{year}{2017}),
  \bibinfo{pages}{1--32}.
\newblock


\bibitem[Gottschlich and Schuhmacher(2014)]%
        {gottschlich2014shortlist}
\bibfield{author}{\bibinfo{person}{Carsten Gottschlich} {and}
  \bibinfo{person}{Dominic Schuhmacher}.} \bibinfo{year}{2014}\natexlab{}.
\newblock \showarticletitle{The shortlist method for fast computation of the
  {E}arth {M}over's {D}istance and finding optimal solutions to transportation
  problems}.
\newblock \bibinfo{journal}{\emph{PLoS ONE}} \bibinfo{volume}{9},
  \bibinfo{number}{10} (\bibinfo{year}{2014}), \bibinfo{pages}{e110214}.
\newblock


\bibitem[Halmos et~al\mbox{.}(2025)]%
        {halmos2025hiref}
\bibfield{author}{\bibinfo{person}{Peter Halmos}, \bibinfo{person}{Julian
  Gold}, \bibinfo{person}{Xinhao Liu}, {and} \bibinfo{person}{Benjamin~J.
  Raphael}.} \bibinfo{year}{2025}\natexlab{}.
\newblock \showarticletitle{Hierarchical refinement: Optimal transport to
  infinity and beyond}. In \bibinfo{booktitle}{\emph{International Conference
  on Machine Learning (ICML)}}.
\newblock


\bibitem[Houry et~al\mbox{.}(2026)]%
        {houry2026gromov}
\bibfield{author}{\bibinfo{person}{Guillaume Houry}, \bibinfo{person}{Jean
  Feydy}, {and} \bibinfo{person}{Fran{\c{c}}ois-Xavier Vialard}.}
  \bibinfo{year}{2026}\natexlab{}.
\newblock \showarticletitle{{Gromov-Wasserstein} at Scale, Beyond Squared
  Norms}. In \bibinfo{booktitle}{\emph{Proceedings of the 43rd International
  Conference on Machine Learning}} \emph{(\bibinfo{series}{Proceedings of
  Machine Learning Research}, Vol.~\bibinfo{volume}{306})}.
  \bibinfo{pages}{44275--44311}.
\newblock


\bibitem[Kerber et~al\mbox{.}(2017)]%
        {jea_hera}
\bibfield{author}{\bibinfo{person}{Michael Kerber}, \bibinfo{person}{Dmitriy
  Morozov}, {and} \bibinfo{person}{Arnur Nigmetov}.}
  \bibinfo{year}{2017}\natexlab{}.
\newblock \showarticletitle{Geometry helps to compare persistence diagrams}.
\newblock \bibinfo{journal}{\emph{Journal of Experimental Algorithmics (JEA)}}
  \bibinfo{volume}{22} (\bibinfo{year}{2017}), \bibinfo{pages}{1--20}.
\newblock


\bibitem[Khamis et~al\mbox{.}(2024)]%
        {khamis2024scalable}
\bibfield{author}{\bibinfo{person}{Abdelwahed Khamis}, \bibinfo{person}{Russell
  Tsuchida}, \bibinfo{person}{Mohamed Tarek}, \bibinfo{person}{Vivien Rolland},
  {and} \bibinfo{person}{Lars Petersson}.} \bibinfo{year}{2024}\natexlab{}.
\newblock \showarticletitle{Scalable optimal transport methods in machine
  learning: A contemporary survey}.
\newblock \bibinfo{journal}{\emph{IEEE Transactions on Pattern Analysis and
  Machine Intelligence}} (\bibinfo{year}{2024}), \bibinfo{pages}{1--20}.
\newblock
\urldef\tempurl%
\url{https://doi.org/10.1109/TPAMI.2024.3379571}
\showDOI{\tempurl}


\bibitem[Kitagawa et~al\mbox{.}(2019)]%
        {kitagawa2019convergence}
\bibfield{author}{\bibinfo{person}{Jun Kitagawa}, \bibinfo{person}{Quentin
  M{\'e}rigot}, {and} \bibinfo{person}{Boris Thibert}.}
  \bibinfo{year}{2019}\natexlab{}.
\newblock \showarticletitle{Convergence of a {N}ewton algorithm for
  semi-discrete optimal transport}.
\newblock \bibinfo{journal}{\emph{Journal of the European Mathematical
  Society}} \bibinfo{volume}{21}, \bibinfo{number}{9} (\bibinfo{year}{2019}),
  \bibinfo{pages}{2603--2651}.
\newblock


\bibitem[Kov{\'a}cs(2015)]%
        {kovacs2015minimum}
\bibfield{author}{\bibinfo{person}{P{\'e}ter Kov{\'a}cs}.}
  \bibinfo{year}{2015}\natexlab{}.
\newblock \showarticletitle{Minimum-cost flow algorithms: an experimental
  evaluation}.
\newblock \bibinfo{journal}{\emph{Optimization Methods and Software}}
  \bibinfo{volume}{30}, \bibinfo{number}{1} (\bibinfo{year}{2015}),
  \bibinfo{pages}{94--127}.
\newblock


\bibitem[Kuhn(1955)]%
        {kuhn1955hungarian}
\bibfield{author}{\bibinfo{person}{Harold~W Kuhn}.}
  \bibinfo{year}{1955}\natexlab{}.
\newblock \showarticletitle{The Hungarian method for the assignment problem}.
\newblock \bibinfo{journal}{\emph{Naval Research Logistics Quarterly}}
  \bibinfo{volume}{2}, \bibinfo{number}{1-2} (\bibinfo{year}{1955}),
  \bibinfo{pages}{83--97}.
\newblock


\bibitem[L{\'e}vy(2015)]%
        {levy2015numerical}
\bibfield{author}{\bibinfo{person}{Bruno L{\'e}vy}.}
  \bibinfo{year}{2015}\natexlab{}.
\newblock \showarticletitle{A numerical algorithm for {L2} semi-discrete
  optimal transport in {3D}}.
\newblock \bibinfo{journal}{\emph{ESAIM: Mathematical Modelling and Numerical
  Analysis}} \bibinfo{volume}{49}, \bibinfo{number}{6} (\bibinfo{year}{2015}),
  \bibinfo{pages}{1693--1715}.
\newblock


\bibitem[L{\'e}vy et~al\mbox{.}(2021)]%
        {levy2021fast}
\bibfield{author}{\bibinfo{person}{Bruno L{\'e}vy}, \bibinfo{person}{Roya
  Mohayaee}, {and} \bibinfo{person}{Sebastian von Hausegger}.}
  \bibinfo{year}{2021}\natexlab{}.
\newblock \showarticletitle{A fast semidiscrete optimal transport algorithm for
  a unique reconstruction of the early {U}niverse}.
\newblock \bibinfo{journal}{\emph{Monthly Notices of the Royal Astronomical
  Society}} \bibinfo{volume}{506}, \bibinfo{number}{1} (\bibinfo{year}{2021}),
  \bibinfo{pages}{1165--1185}.
\newblock


\bibitem[Li et~al\mbox{.}(2024)]%
        {li2023hilbert}
\bibfield{author}{\bibinfo{person}{Tao Li}, \bibinfo{person}{Cheng Meng},
  \bibinfo{person}{Hongteng Xu}, {and} \bibinfo{person}{Jun Yu}.}
  \bibinfo{year}{2024}\natexlab{}.
\newblock \showarticletitle{Hilbert curve projection distance for distribution
  comparison}.
\newblock \bibinfo{journal}{\emph{IEEE Transactions on Pattern Analysis and
  Machine Intelligence}} \bibinfo{volume}{46}, \bibinfo{number}{7}
  (\bibinfo{year}{2024}), \bibinfo{pages}{4993--5007}.
\newblock


\bibitem[Mahey et~al\mbox{.}(2023)]%
        {mahey2023fast}
\bibfield{author}{\bibinfo{person}{Guillaume Mahey}, \bibinfo{person}{Laetitia
  Chapel}, \bibinfo{person}{Gilles Gasso}, \bibinfo{person}{Cl{\'e}ment Bonet},
  {and} \bibinfo{person}{Nicolas Courty}.} \bibinfo{year}{2023}\natexlab{}.
\newblock \showarticletitle{Fast optimal transport through sliced generalized
  {Wasserstein} geodesics}.
\newblock \bibinfo{journal}{\emph{Advances in Neural Information Processing
  Systems}}  \bibinfo{volume}{36} (\bibinfo{year}{2023}),
  \bibinfo{pages}{35350--35385}.
\newblock


\bibitem[M{\'e}rigot(2011)]%
        {merigot2011multiscale}
\bibfield{author}{\bibinfo{person}{Quentin M{\'e}rigot}.}
  \bibinfo{year}{2011}\natexlab{}.
\newblock \showarticletitle{A multiscale approach to optimal transport}.
\newblock \bibinfo{journal}{\emph{Computer Graphics Forum}}
  \bibinfo{volume}{30}, \bibinfo{number}{5} (\bibinfo{year}{2011}),
  \bibinfo{pages}{1583--1592}.
\newblock


\bibitem[Morovic and Sun(2003)]%
        {morovic2003accurate}
\bibfield{author}{\bibinfo{person}{J{\'a}n Morovic} {and}
  \bibinfo{person}{Pei-Li Sun}.} \bibinfo{year}{2003}\natexlab{}.
\newblock \showarticletitle{Accurate {3D} image colour histogram
  transformation}.
\newblock \bibinfo{journal}{\emph{Pattern Recognition Letters}}
  \bibinfo{volume}{24}, \bibinfo{number}{11} (\bibinfo{year}{2003}),
  \bibinfo{pages}{1725--1735}.
\newblock


\bibitem[Negrini and Nurbekyan(2024)]%
        {negrini2024applications}
\bibfield{author}{\bibinfo{person}{Elisa Negrini} {and} \bibinfo{person}{Levon
  Nurbekyan}.} \bibinfo{year}{2024}\natexlab{}.
\newblock \showarticletitle{Applications of no-collision transportation maps in
  manifold learning}.
\newblock \bibinfo{journal}{\emph{SIAM Journal on Mathematics of Data Science}}
  \bibinfo{volume}{6}, \bibinfo{number}{1} (\bibinfo{year}{2024}),
  \bibinfo{pages}{97--126}.
\newblock


\bibitem[Nurbekyan et~al\mbox{.}(2020)]%
        {nurbekyan2020no}
\bibfield{author}{\bibinfo{person}{Levon Nurbekyan}, \bibinfo{person}{Alexander
  Iannantuono}, {and} \bibinfo{person}{Adam~M Oberman}.}
  \bibinfo{year}{2020}\natexlab{}.
\newblock \showarticletitle{No-collision transportation maps}.
\newblock \bibinfo{journal}{\emph{Journal of Scientific Computing}}
  \bibinfo{volume}{82}, \bibinfo{number}{2} (\bibinfo{year}{2020}),
  \bibinfo{pages}{45}.
\newblock


\bibitem[Oberman and Ruan(2020)]%
        {oberman2020solution}
\bibfield{author}{\bibinfo{person}{Adam~M Oberman} {and}
  \bibinfo{person}{Yuanlong Ruan}.} \bibinfo{year}{2020}\natexlab{}.
\newblock \showarticletitle{Solution of optimal transportation problems using a
  multigrid linear programming approach}.
\newblock \bibinfo{journal}{\emph{Journal of Computational Mathematics}}
  \bibinfo{volume}{38}, \bibinfo{number}{6} (\bibinfo{year}{2020}),
  \bibinfo{pages}{933--951}.
\newblock


\bibitem[Peyr{\'e} and Cuturi(2019)]%
        {peyre2019computational}
\bibfield{author}{\bibinfo{person}{Gabriel Peyr{\'e}} {and}
  \bibinfo{person}{Marco Cuturi}.} \bibinfo{year}{2019}\natexlab{}.
\newblock \showarticletitle{Computational optimal transport: With applications
  to data science}.
\newblock \bibinfo{journal}{\emph{Foundations and Trends{\textregistered} in
  Machine Learning}} \bibinfo{volume}{11}, \bibinfo{number}{5-6}
  (\bibinfo{year}{2019}), \bibinfo{pages}{355--607}.
\newblock


\bibitem[Rabin et~al\mbox{.}(2011)]%
        {rabin2011wasserstein}
\bibfield{author}{\bibinfo{person}{Julien Rabin}, \bibinfo{person}{Gabriel
  Peyr{\'e}}, \bibinfo{person}{Julie Delon}, {and} \bibinfo{person}{Marc
  Bernot}.} \bibinfo{year}{2011}\natexlab{}.
\newblock \showarticletitle{Wasserstein barycenter and its application to
  texture mixing}. In \bibinfo{booktitle}{\emph{International Conference on
  Scale Space and Variational Methods in Computer Vision}}. Springer,
  \bibinfo{pages}{435--446}.
\newblock


\bibitem[Santambrogio(2015)]%
        {santambrogio2015optimal}
\bibfield{author}{\bibinfo{person}{Filippo Santambrogio}.}
  \bibinfo{year}{2015}\natexlab{}.
\newblock \bibinfo{booktitle}{\emph{Optimal transport for applied
  mathematicians}}. Vol.~\bibinfo{volume}{87}.
\newblock \bibinfo{publisher}{Springer}.
\newblock


\bibitem[Scetbon and Cuturi(2022)]%
        {scetbon2022low}
\bibfield{author}{\bibinfo{person}{Meyer Scetbon} {and} \bibinfo{person}{Marco
  Cuturi}.} \bibinfo{year}{2022}\natexlab{}.
\newblock \showarticletitle{Low-rank optimal transport: Approximation,
  statistics and debiasing}.
\newblock \bibinfo{journal}{\emph{Advances in Neural Information Processing
  Systems}}  \bibinfo{volume}{35} (\bibinfo{year}{2022}),
  \bibinfo{pages}{6802--6814}.
\newblock


\bibitem[Schmitzer(2016)]%
        {schmitzer2016sparse}
\bibfield{author}{\bibinfo{person}{Bernhard Schmitzer}.}
  \bibinfo{year}{2016}\natexlab{}.
\newblock \showarticletitle{A sparse multiscale algorithm for dense optimal
  transport}.
\newblock \bibinfo{journal}{\emph{Journal of Mathematical Imaging and Vision}}
  \bibinfo{volume}{56} (\bibinfo{year}{2016}), \bibinfo{pages}{238--259}.
\newblock


\bibitem[Schmitzer and Schn{\"o}rr(2013)]%
        {schmitzer2013hierarchical}
\bibfield{author}{\bibinfo{person}{Bernhard Schmitzer} {and}
  \bibinfo{person}{Christoph Schn{\"o}rr}.} \bibinfo{year}{2013}\natexlab{}.
\newblock \showarticletitle{A hierarchical approach to optimal transport}. In
  \bibinfo{booktitle}{\emph{International Conference on Scale Space and
  Variational Methods in Computer Vision}}. Springer,
  \bibinfo{pages}{452--464}.
\newblock


\bibitem[Thornton and Cuturi(2023)]%
        {thornton2023rethinking}
\bibfield{author}{\bibinfo{person}{James Thornton} {and} \bibinfo{person}{Marco
  Cuturi}.} \bibinfo{year}{2023}\natexlab{}.
\newblock \showarticletitle{Rethinking initialization of the {S}inkhorn
  algorithm}. In \bibinfo{booktitle}{\emph{International Conference on
  Artificial Intelligence and Statistics (AISTATS)}}. PMLR,
  \bibinfo{pages}{8682--8698}.
\newblock


\bibitem[Tomizawa(1971)]%
        {tomizawa1971some}
\bibfield{author}{\bibinfo{person}{Nobuaki Tomizawa}.}
  \bibinfo{year}{1971}\natexlab{}.
\newblock \showarticletitle{On some techniques useful for solution of
  transportation network problems}.
\newblock \bibinfo{journal}{\emph{Networks}} \bibinfo{volume}{1},
  \bibinfo{number}{2} (\bibinfo{year}{1971}), \bibinfo{pages}{173--194}.
\newblock


\bibitem[Turpin et~al\mbox{.}(2014)]%
        {turpin2014capt}
\bibfield{author}{\bibinfo{person}{Matthew Turpin}, \bibinfo{person}{Nathan
  Michael}, {and} \bibinfo{person}{Vijay Kumar}.}
  \bibinfo{year}{2014}\natexlab{}.
\newblock \showarticletitle{{CAPT}: Concurrent assignment and planning of
  trajectories for multiple robots}.
\newblock \bibinfo{journal}{\emph{The International Journal of Robotics
  Research}} \bibinfo{volume}{33}, \bibinfo{number}{1} (\bibinfo{year}{2014}),
  \bibinfo{pages}{98--112}.
\newblock


\bibitem[Vaidya(1989)]%
        {vaidya1989geometry}
\bibfield{author}{\bibinfo{person}{Pravin~M. Vaidya}.}
  \bibinfo{year}{1989}\natexlab{}.
\newblock \showarticletitle{Geometry helps in matching}.
\newblock \bibinfo{journal}{\emph{SIAM J. Comput.}} \bibinfo{volume}{18},
  \bibinfo{number}{6} (\bibinfo{year}{1989}), \bibinfo{pages}{1201--1225}.
\newblock


\bibitem[Villaescusa-Navarro et~al\mbox{.}(2021)]%
        {villaescusa2021camels}
\bibfield{author}{\bibinfo{person}{Francisco Villaescusa-Navarro},
  \bibinfo{person}{Daniel Angl{\'e}s-Alc{\'a}zar}, \bibinfo{person}{Shy Genel},
  \bibinfo{person}{David~N. Spergel}, \bibinfo{person}{Rachel~S. Somerville},
  \bibinfo{person}{Romeel Dave}, \bibinfo{person}{Annalisa Pillepich},
  \bibinfo{person}{Lars Hernquist}, \bibinfo{person}{Dylan Nelson},
  \bibinfo{person}{Paul Torrey}, {et~al\mbox{.}}}
  \bibinfo{year}{2021}\natexlab{}.
\newblock \showarticletitle{The {CAMELS} Project: Cosmology and Astrophysics
  with Machine-learning Simulations}.
\newblock \bibinfo{journal}{\emph{The Astrophysical Journal}}
  \bibinfo{volume}{915}, \bibinfo{number}{1} (\bibinfo{year}{2021}),
  \bibinfo{pages}{71}.
\newblock
\urldef\tempurl%
\url{https://doi.org/10.3847/1538-4357/abf7ba}
\showDOI{\tempurl}


\bibitem[Villani(2008)]%
        {villani2008optimal}
\bibfield{author}{\bibinfo{person}{C{\'e}dric Villani}.}
  \bibinfo{year}{2008}\natexlab{}.
\newblock \bibinfo{booktitle}{\emph{Optimal transport: old and new}}.
  Vol.~\bibinfo{volume}{338}.
\newblock \bibinfo{publisher}{Springer}.
\newblock


\bibitem[Xia et~al\mbox{.}(2026a)]%
        {xia2026hello}
\bibfield{author}{\bibinfo{person}{Wenzhou Xia}, \bibinfo{person}{Qiaoqiao
  Ding}, \bibinfo{person}{Jingwei Liang}, {and} \bibinfo{person}{Xiaoqun
  Zhang}.} \bibinfo{year}{2026}\natexlab{a}.
\newblock \showarticletitle{Dual-guided Hierarchical Edge Localization for
  Large-scale Optimal Transport Across Dimensions}.
\newblock \bibinfo{journal}{\emph{arXiv preprint arXiv:2609.13010}}
  (\bibinfo{year}{2026}).
\newblock


\bibitem[Xia et~al\mbox{.}(2026b)]%
        {xia2026memory}
\bibfield{author}{\bibinfo{person}{Wenzhou Xia}, \bibinfo{person}{Ya-Nan Zhu},
  \bibinfo{person}{Jingwei Liang}, {and} \bibinfo{person}{Xiaoqun Zhang}.}
  \bibinfo{year}{2026}\natexlab{b}.
\newblock \showarticletitle{A Memory-Efficient Hierarchical Algorithm for
  Large-scale Optimal Transport Problems}. In \bibinfo{booktitle}{\emph{The
  Fourteenth International Conference on Learning Representations}}.
\newblock


\end{thebibliography}

\appendix

\section{The sparse auction algorithm}
\label{sec:sparse_auction}

The auction algorithm \cite{bertsekas1988auction} is a very simple method that yields arbitrarily accurate solutions to the assignment problem.

Intuitively, each point of $\source$ wants to obtain the object (a point in $\target$) that minimizes the distance it has to travel to obtain it and the price it pays for it, \ie $v_{ij} \defeq c(x_i,y_j) + \dual_j$.
The algorithm chooses a candidate $x_i$, assigns the currently optimal item to it $j_1 \defeq \argmin_j v_{ij}$. Then, in order to keep it, $x_i$ increases the price of the item by $\dual_{j_1}\pluseq v_{ij_2} - v_{ij_1} + \varepsilon$, where $j_2$ is the second best option and $\varepsilon$ is a fixed offset to avoid infinite cycles of bidding.
The reason why the price $\dual_{j_1}$ has to increase by the difference with the second best option is intuitive: if the second best option is significantly worse, then $x_i$ is ready to pay a lot to obtain $j_1$. Vice-versa, if the second best choice is almost as good, then $x_i$ has less interest in obtaining $j_1$.
If $y_{j_1}$ was already assigned to another $x'$, then $x'$ is added back to the set of points to process. The algorithm runs until every point in $\source$ has a stable assignment.

When looking for the best candidate, considering all possible points yields a quadratic complexity in $n$ per round. The sparse auction restricts the candidates to a subset given in input.

This algorithm, with a warm start given by the current prices and assignment, is described in \algref{alg:auction_merge}. The precision parameter $\varepsilon$ we use is given in \eqref{eq:eps_schedule}.

\begin{algorithm}
\caption{\protect\auctionMerge}
\label{alg:auction_merge}
\KwData{candidates $\cand(i)$, $\varepsilon > 0$, assignment $\match$, potentials $\dual\in\R^n$}
\KwResult{$\match$ and $\dual$, $\varepsilon$-optimal on $\cand$}
$v_{ij} \defeq c(x_i,y_j) + \dual_j$\;
$U \gets \range{n}$\;
\While{$U \neq \emptyset$}{
    $i \gets \text{pop}(U)$\;
    $j_1 \gets \argmin_{j\in\cand(i)} v_{ij}$\;
    $\dual_{j_1} \gets \dual_{j_1} + \min_{j\in\cand(i)\setminus\{j_1\}} v_{ij} - v_{ij_1} + \varepsilon$\;
    $U \gets U \cup \match^{-1}(j_1) \setminus \{i\}$\;
    $\match(i) \gets j_1$\;
}
\Return{$\match, \dual$}\;
\end{algorithm}

This algorithm can be made parallel \cite{bertsekas1991parallel} very simply by letting independent threads follow eviction chains.

\section{Optimized bounds for the discrete c-transform}
\label{sec:c_transform_bounds}

As the c-transform boils down to finding a nearest neighbor in a lifted space, we apply a reasoning standard in acceleration structure design by deriving a lower bound to prune unnecessary exploration \cite{fukunaga1975branch}. We choose it to be compatible with the kd-tree structure and in a way that allows us to build the tree in $\R^d$ instead of in $\R^{d+1}$.

\begin{figure}
    \centering
    \begin{overpic}{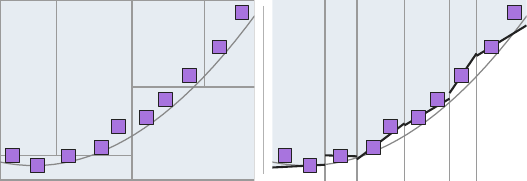}
    \end{overpic}
    \caption{C-transform acceleration structure comparison. This figure illustrates the difference between building a kd-tree in the lifted space (left) or in the base space with custom bounds (right). While both provide the exact answer, the proposed construction prunes regions of space much more efficiently.}
    \label{fig:lifted_kdtree}
\end{figure}

Let $x$ be the query point and $\cell$ be a cell of a kd-tree, containing the points $\{y_j\}_{j\in I(\cell)}$. We denote $h_j \defeq \sn{y_j} + \dual_j$, and consider any $a \in \R^d$:
\begin{align*}
    \dual^c(x) &= \min_j \sn{x-y_j} + \dual_j \\
    &= \min_j \sn{x} - 2 \langle x, y_j\rangle + \sn{y_j} + \dual_j \\
    &= \sn{x} + \min_j \langle -2 x, y_j\rangle + h_j \\
    &= \sn{x} + \min_j \langle a - a -2 x, y_j\rangle + h_j \\
    &\geq \sn{x} + \min_j \underbrace{\langle a -2 x, y_j\rangle}_{\text{independent of $\dual$}} + \underbrace{\min_j h_j - \langle a,y_j \rangle}_{H(\cell)} \\
    &\geq \sn{x} + \min_{z\in \cell} \langle a -2 x, z\rangle + H(\cell),
\end{align*}
where $H(\cell)$ can be precomputed once at construction as it does not depend on $x$, and $\min_{z\in \cell} \langle a -2 x, z\rangle$ is attained at the corners of the box. To make the bound as tight as possible for queries near their optimum, we want $a \approx 2x$. As a reliable guess, we choose the mean of the source points currently assigned to the points of $\cell$, \ie $a = \frac{2}{|I(\cell)|} \sum_{j\in I(\cell)} x_{\match^{-1}(j)}$. 

Hence, during the recursion in a kd-tree, we avoid exploring $\cell$ if the current best value is lower than the bound.
In our experiments, this bound drastically improves the runtime of the query. Note that the Hera library \cite{jea_hera} also uses a kd-tree in $\R^d$ for the same query, but using the bound $\text{dist}(\cell,x)^2 + \min_{j\in \cell} \dual_j$, we show in the supplementary material that our approach is several times faster.
However, the bound of Hera works for any convex cost so we use it for non-quadratic problems, as shown in the supplementary material.

\section{Convergence of the method}
\label{app:cvg}

The duality gap can be written per point as:
\begin{align*}
C(\match) - C(\bidual,\dual) &= \sum_i \Big[ c(x_i,y_{\match(i)}) + \dual_i -  \bidual_i \Big] \\
&= \sum_i \Big[ c(x_i,y_{\match(i)}) + \dual_{\match(i)} -  \bidual_i \Big]\\
&= \sum_i \Big[ \big( c(x_i,y_{\match(i)}) + \dual_{\match(i)} \big) -  \min_j\big( c(x_i,y_j) + \dual_j \big) \Big].
\end{align*}
where we first replace $\dual_i$ by $\dual_{\match(i)}$ as it is a simple rearrangement of the sum since $\match$ is a bijection, and where we use the fact that we set $\bidual = \dual^c$. 

The sparse auction only guarantees \cite{bertsekas1988auction} that each $c(x_i,y_{\match(i)}) + \dual_{\match(i)}$ is within $\varepsilon$ of the minimum over the candidate edges $(i,j) \in \cand$. Hence, if $I \subset \cand$, each term is at most $\varepsilon$, so the gap goes to zero with $\varepsilon$ (which is guaranteed by the schedule). Otherwise, $I$ adds new edges to $\cand$. Since there are at most $n^2$ edges, the algorithm terminates, as in column generation \cite{desaulniers2005column,schmitzer2013hierarchical}.
While BSP matchings are not required for convergence, we show in the ablation study in the supplementary material that they are the key elements that make our approach orders of magnitude faster than either standard geometric auction \cite{jea_hera}, or pure column-generation.

\section{Other instances}
\label{sec:multi_instance}

\begin{figure*}
    \centering
    \includegraphics{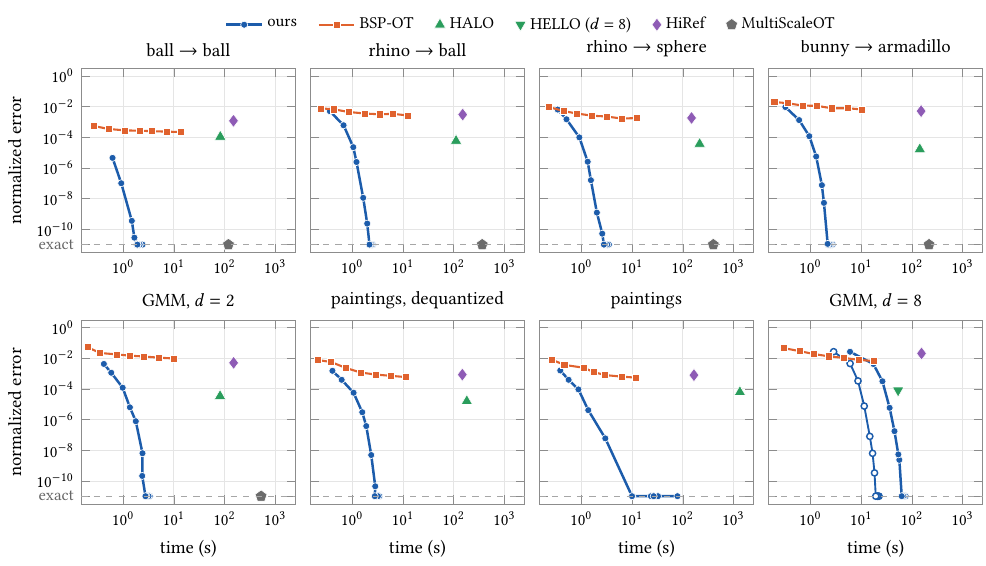}
    \caption{Time and normalized error of the returned assignment on several instances of $n = 100$k points. Errors normalized as $(C - C^\star) / (\bar{C} - C^\star)$, where $C^\star$ is the optimal cost and $\bar{C}$ is a random assignment, to account for the fact that distances increase with dimension. Ours: precision $\epsilon$ from $10^{-1}$ to $10^{-12}$ (hollow markers: our GPU version for $d=8$). BSP-OT: from $16$ to $1024$ BSP matchings. Mean over $3$ runs. MultiScaleOT \cite{schmitzer2016sparse} handles $2$ and $3$ dimensions only, and runs out of memory on the paintings ($22$\,GB). HALO \cite{xia2026memory} handles $2$ and $3$ dimensions only. On GMM with $d = 8$, we run HELLO~\cite{xia2026hello}, its extension to higher dimensions.}
    \label{fig:more_instances}
\end{figure*}

\begin{figure*}
    \centering
    \includegraphics[width=\textwidth]{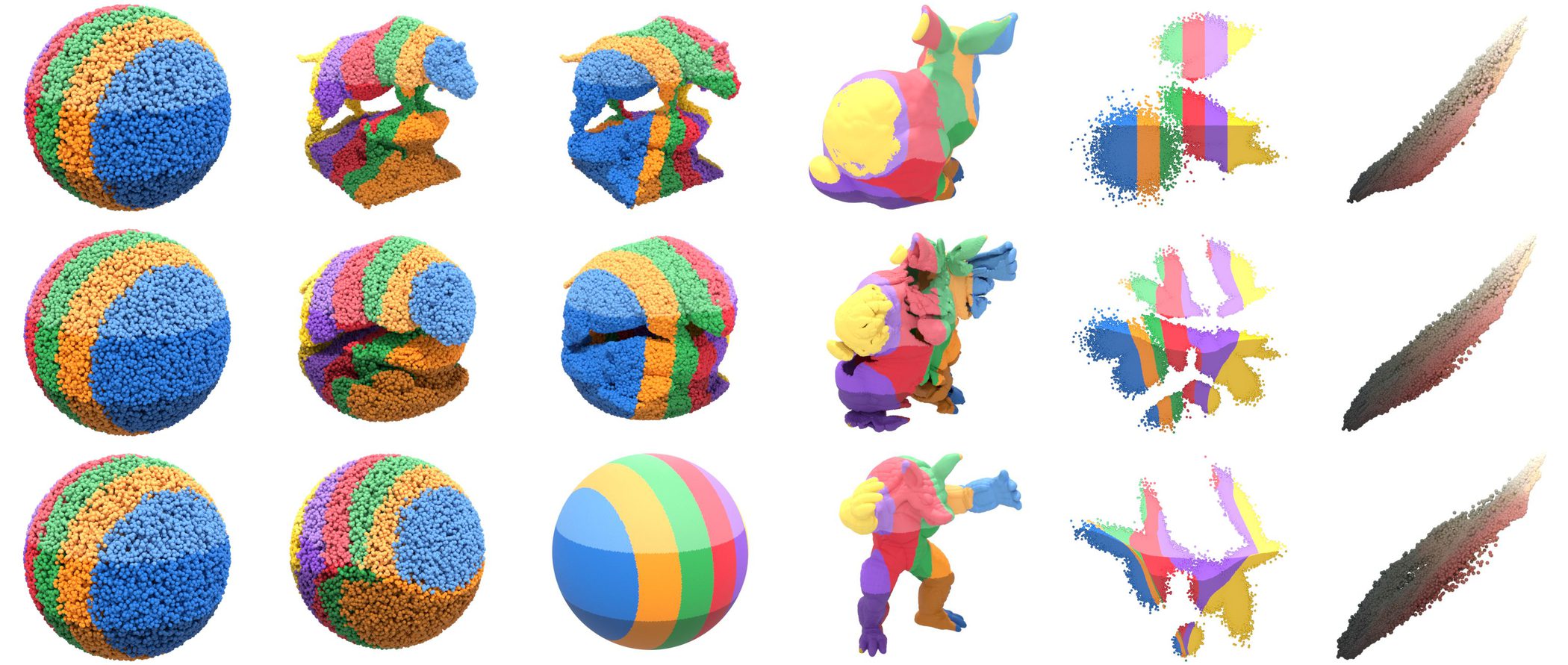}
    \caption{ We display the optimal assignment computed with our method at $\epsilon=10^{-12}$. Ball: uniform samples of a ball. Rhino: the volume samples of the shattered rhino. Sphere: Fibonacci points on a sphere. GMM: two independent mixtures of $8$ Gaussians. Bunny $\to$ armadillo: blue noise samples of the two surfaces. Paintings: the colors of two paintings in RGB, the number of points being that of the pixels of the images resized to about $100$k pixels, so that the pixels of a same color are duplicate points. Paintings, dequantized: the same colors, each pixel jittered inside its quantization cell.}
    \label{fig:multi_instance_renders}
\end{figure*}

We show comparisons on more varied instances and dimensions in \figref{fig:more_instances}, rendered in \figref{fig:multi_instance_renders}. As the plans of HALO and HELLO violate the marginals slightly, their errors are those of the feasible plans rounded from them \cite{altschuler2017near} (as done by the authors).

\clearpage


\section*{Supplementary material}

# Scalable Exact Optimal Transport Assignments: Supplementary Material


BAPTISTE GENEST, Université Claude Bernard Lyon 1, CNRS, INSA Lyon, France
DAVID COEURJOLLY, CNRS, Université Claude Bernard Lyon 1, INSA Lyon, France


## 1 COMPARISON TO GEOMLOSS

GeomLoss [Feydy 2020; Feydy et al. 2019] does not return an assignment but estimates $W_2^2$ with a debiased Sinkhorn divergence. Fig. 1 compares this estimate to the cost of our assignment, on subsamples of the shattered rhino of the paper, for several values of its two parameters. The blur is the length scale below which the plan is smoothed by entropic regularization. A smaller blur is more accurate but slower. The scaling factor $\sigma$ shrinks the blur at each iteration, from the size of the cloud down to the target blur. A factor closer to 1 is more accurate but slower. Experiment performed on an NVIDIA RTX A5000 GPU. On very large instances, we observe that our method is an order of magnitude faster and can reach arbitrary levels of precision.

## 2 ABLATION STUDY

We remove or replace one ingredient of the solver (Algorithm 3) at a time, at precision $\epsilon = 10^{-6}$, on the armadillo to ball model:

- *No source moving*: BSP matchings use the input sources instead of the moved ones (*i.e.* $\tilde{X} = X$ when computing the BSP matchings).
- *No argmin edges*: argmin edges $I$ are not added to the candidates $\mathcal{N}$.
- *Slices instead of BSP*: matchings by sorting projections on random lines.
- *k-NN instead of BSP*: candidates constructed from the 24 nearest targets of each moved source.
- *Lifted kd-tree*: the c-transform searches a kd-tree on the lifted points $(y_j, h_j) \in \mathbb{R}^{d+1}$ instead of our bound in $\mathbb{R}^d$.
- *Bound of Hera*: the c-transform prunes a cell of the kd-tree in $\mathbb{R}^d$ with the squared distance from the query to its box plus the lowest price in the cell [Kerber et al. 2017], instead of our bound (Appendix B).

And truly alternative solver loops, with our accelerations:

- *Geometric auction*: the auction considers all possible targets, but using our accelerating structure, like [Kerber et al. 2017].
- *Column generation*: solving exactly the problem on an edge subset (using the network simplex), then using the c-transform to add new candidate edges, until convergence. Exact output.

Results are in Tab. 1. Without argmin edges, the lower bound stalls and no certification gap is produced. With nearest neighbors, the solver does not converge at $n = 100$k. The Hera-like auction and column generation reach the target precision but are two orders of magnitude slower.


Authors' addresses: Baptiste Genest, Université Claude Bernard Lyon 1, CNRS, INSA Lyon, France, baptiste.genest@liris.cnrs.fr; David Coeurjolly, CNRS, Université Claude Bernard Lyon 1, INSA Lyon, France, david.coeurjolly@cnrs.fr.


Table 1. Ablations at $\epsilon = 10^{-6}$. Times in seconds, time ratios to our full solver, errors relative to the optimum. Bold red: the assignment did not converge. n.c.: not certified, the gap is still above $\epsilon$ after 100 rounds.

| | $n = 10$k | | | $n = 100$k | | |
|---|---|---|---|---|---|---|
| Variant | time | ratio | error | time | ratio | error |
| Ours | 0.377 | 1.0× | **0** | 4.57 | 1.0× | 1.1e-9 |
| No source moving | 0.422 | 1.1× | **0** | 10.9 | 2.4× | 6.8e-8 |
| No argmin edges | n.c. | | 6.7e-8 | n.c. | | 1.8e-8 |
| Slices instead of BSP | 0.921 | 2.4× | **0** | 25.0 | 5.5× | 1.2e-10 |
| 24-NN instead of BSP | 2.22 | 5.9× | **0** | **n.c.** | | **4.8e-1** |
| Lifted kd-tree | 0.488 | 1.3× | **0** | 18.2 | 4.0× | 1.5e-10 |
| Bound of Hera | 0.487 | 1.3× | **0** | 12.9 | 2.8× | 1.2e-9 |
| Hera-like auction | 10.2 | 26.9× | **0** | 897 | 196.3× | 9.6e-10 |
| Column generation | 11.0 | 29.1× | **0** | 1460 | 319.5× | 1.4e-12 |

This experiment validates that all the ingredients of our method are decisive in quality or in speed. Some ingredients are essential. Without efficient primal proposals, the auction or exact subset solvers are too slow. Without the dual proposals, the gap is unknown and important candidates are missed.

## 3 DIMENSION AND COST

Fig. 2 gives the time to certify the same relative gap

$$(C(T) - C(\varphi, \psi))/C(\varphi, \psi) \leq \epsilon,$$

between $n = 100$k samples of two independent mixtures of 8 Gaussians, the GMM instance of the paper, with the squared Euclidean cost. On the CPU, the time grows quickly with the dimension. The number of rounds grows much less, so the growth comes from the cost of a round, mostly the c-transform, whose kd-tree prunes less as the dimension grows.

We also provide a GPU version, where the kd-tree is replaced by an exhaustive scan of all pairs of points. The BSP matchings are computed on the GPU as well, while the auction stays on the CPU. The CPU version is faster in low dimension, but the time of the GPU version scales linearly in higher dimension, where it is much faster than the CPU. This GPU implementation has been done solely by Claude.

Our bound is specific to the squared Euclidean cost, but the solver applies to any cost $c(x, y) = f(|x - y|)$ with $f$ increasing, with the bound of Hera $f(\text{dist}(Q, x)) + \min_{j \in Q} \psi_j$ in the c-transform. Tab. 2 runs it on the same instance in 3 dimensions for $|x - y|^p$, $p \in \{1, 3/2, 2, 3\}$. Every cost is certified within a similar number of rounds, and in a time comparable to that of the squared cost with the same bound.

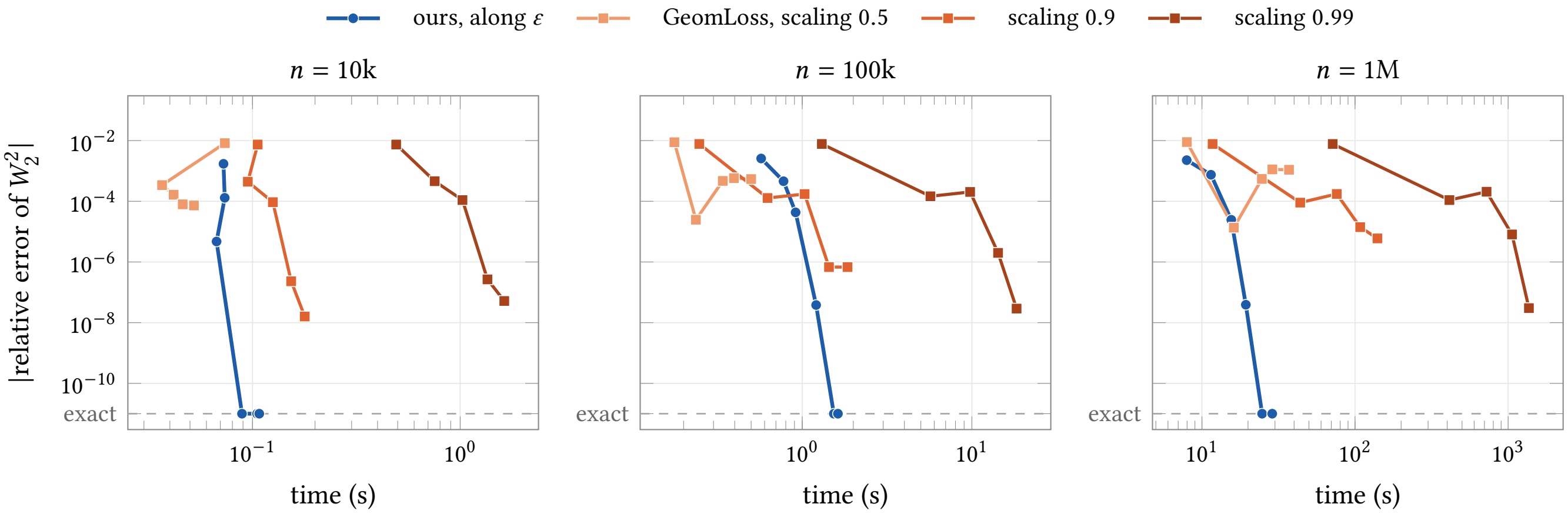


Fig. 1. Relative error of the estimate of $W_2^2$ against time, on random subsamples of the shattered rhino of $n = 10$k, 100k and 1M points. Ours: cost of the returned assignment, precision from $10^{-2}$ to $10^{-12}$. GeomLoss: blur from $10^{-1}$ to $10^{-3}$, one curve per $\sigma$ factor. For both methods, the curves follow the $\epsilon$ parameter used in auction as an accuracy parameter. “exact” marks a zero error.

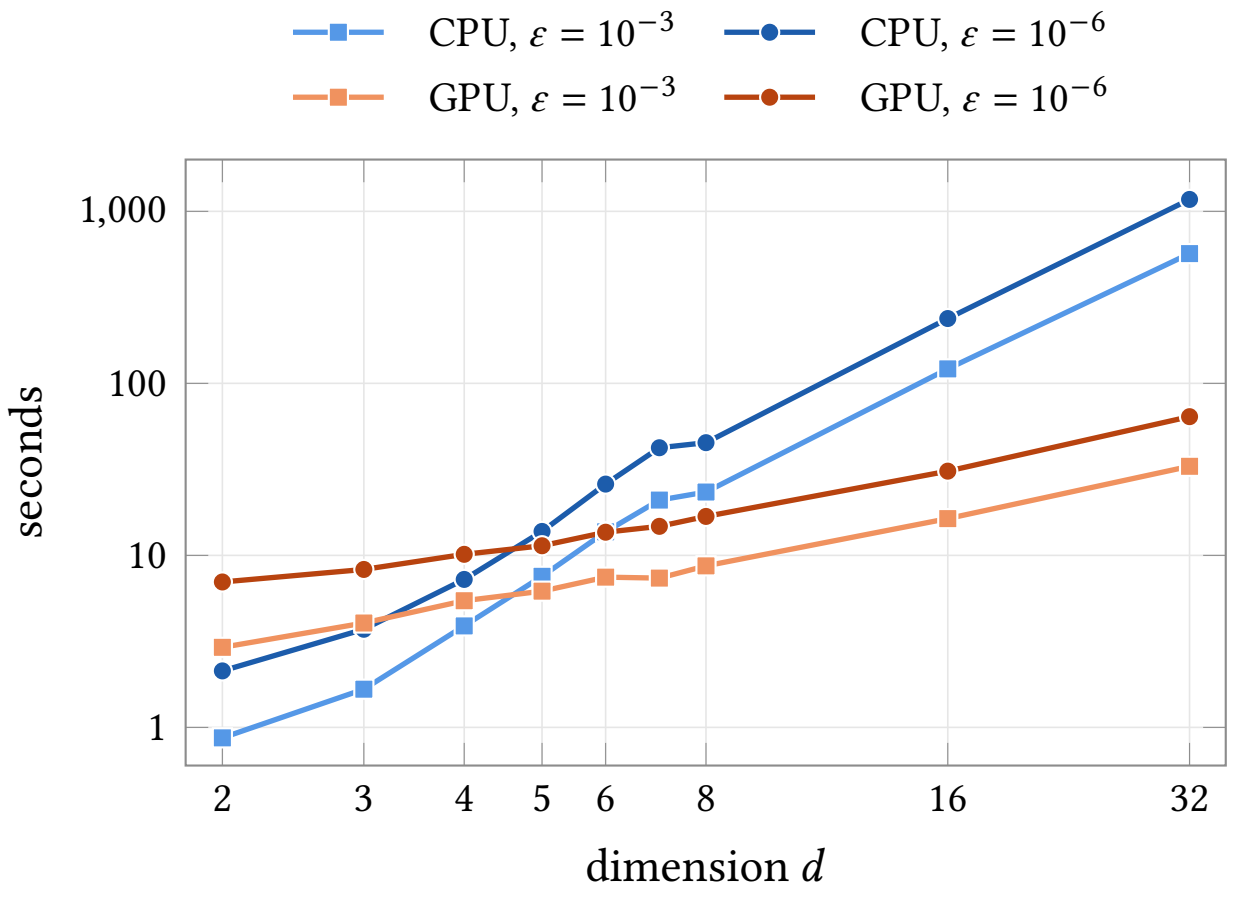


Fig. 2. Time to certify $(C(T) - C(\varphi, \psi))/C(\varphi, \psi) \leq \epsilon$ against the dimension, between $n = 100$k samples of two mixtures of 8 Gaussians, squared Euclidean cost. CPU: kd-tree c-transform, 16 threads. GPU: exhaustive c-transform on an NVIDIA RTX A5000, with the auction on the CPU. Mean over 3 runs.

## 4 IMPACT OF CLUSTERING ON RUNTIME

Fig. 3 measures how clustering affects convergence time. Sources and targets are sampled from two independent mixtures of 20 isotropic Gaussians in 2D, centers drawn uniformly in $[0, 1]^2$, and the same standard deviation $\sigma$. When $\sigma$ decreases, the GMM becomes more and more clustered. At low precision, the runtime is unaffected. At high precisions, the auction can only make small price improvements and the kd-tree used in the c-transform is less and less efficient. The number of rounds grows much less than the runtime, so the growth comes from the cost of a round.

Table 2. Time and rounds to certify $(C(T) - C(\varphi, \psi))/C(\varphi, \psi) \leq \epsilon$ for the costs $|x - y|^p$, on the instance of Fig. 2 in 3 dimensions. The c-transform uses the bound of Hera, except on the last line. Mean over 3 runs, 16 threads.

| | $\varepsilon = 10^{-3}$ | | $\varepsilon = 10^{-6}$ | |
|---|---|---|---|---|
| cost | seconds | rounds | seconds | rounds |
| $\lvert x - y\rvert$ | 14.7 | 6 | 39.1 | 13 |
| $\lvert x - y\rvert^{3/2}$ | 16.3 | 6 | 33.5 | 11 |
| $\lvert x - y\rvert^2$ | 11.4 | 6 | 25.0 | 12 |
| $\lvert x - y\rvert^3$ | 13.7 | 7 | 26.2 | 13 |
| $\lvert x - y\rvert^2$, our bound | 2.5 | 6 | 5.5 | 12 |

## 5 FAILURE CASE OF BSP-OT

The worst case of BSP-OT [Genest et al. 2025] is the transport of a point cloud $X$ to a noisy copy of itself $X + \sigma\mathcal{N}(0, I)$, whose optimal assignment is close to the identity: BSP cuts separate many points from their copy, and the greedy merge fails to get out of the local minima. In Fig. 4, we plot the relative error for various $\sigma$, on $n = 10$k uniform samples of the unit square. Ours, at $\epsilon = 10^{-6}$, finds the optimum at every noise level. BSP-OT with 512 BSP matchings is exact below $\sigma = 0.03$ times the mean nearest-neighbor spacing.

## REFERENCES


Jean Feydy. 2020. *Geometric data analysis, beyond convolutions*. Ph. D. Dissertation. Université Paris-Saclay.

Jean Feydy, Pierre Roussillon, Alain Trouvé, and Pietro Gori. 2019. Fast and scalable optimal transport for brain tractograms. In *Medical Image Computing and Computer Assisted Intervention (MICCAI)*. Springer, 636–644.

Baptiste Genest, Nicolas Bonneel, Vincent Nivoliers, and David Coeurjolly. 2025. BSP-OT: Sparse transport plans between discrete measures in loglinear time. *ACM Transactions on Graphics* 44, 6 (2025). https://doi.org/10.1145/3763281

Michael Kerber, Dmitriy Morozov, and Arnur Nigmetov. 2017. Geometry helps to compare persistence diagrams. *Journal of Experimental Algorithmics (JEA)* 22 (2017), 1–20.

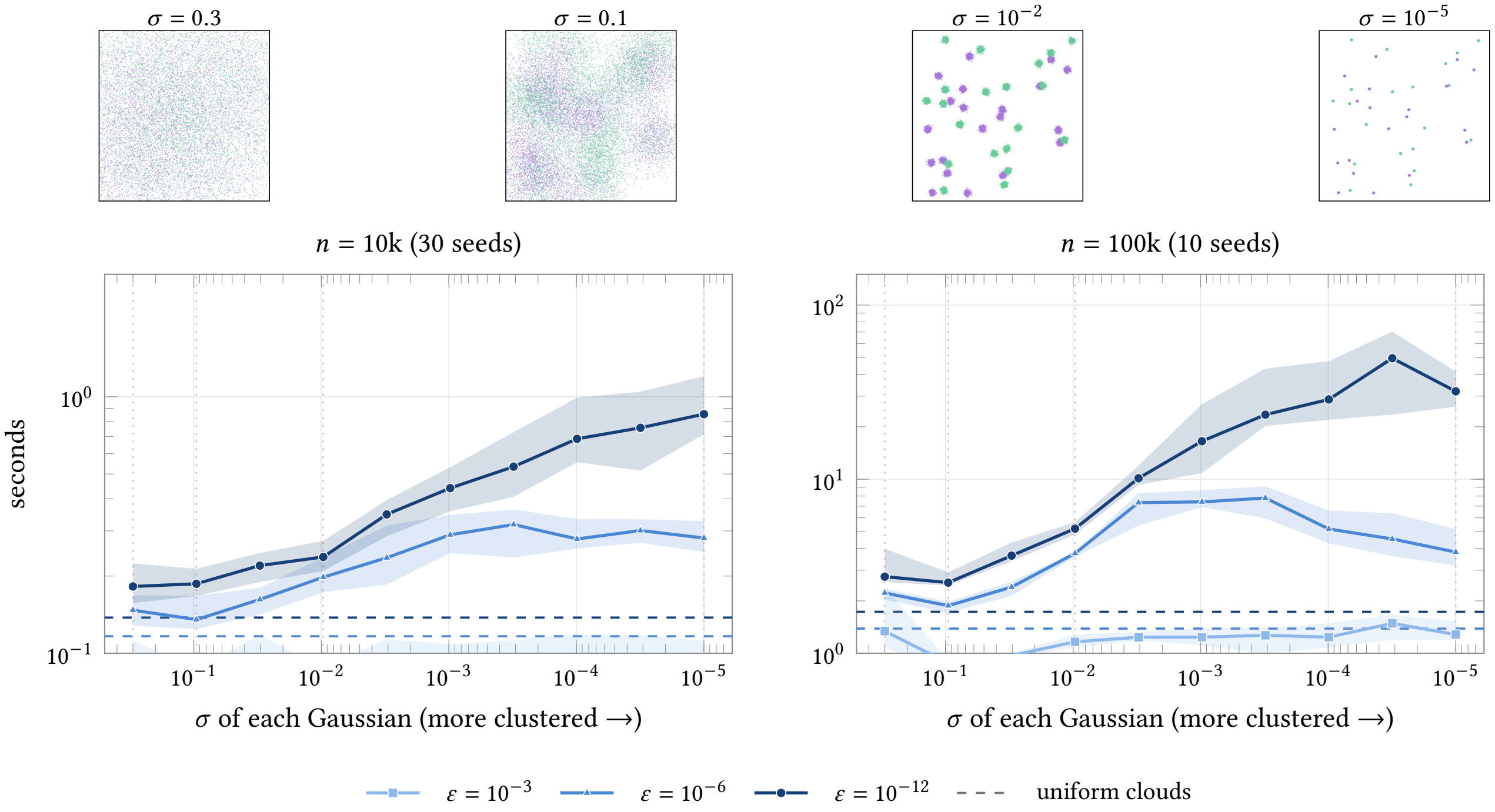


Fig. 3. Runtime between two mixtures of 20 isotropic Gaussians of standard deviation $\sigma$, for $n$ = 10k and 100k points. Top: sources and targets of one run. Curves: median over 30 runs. Dashed: two uniform clouds on $[0, 1]^2$ at the same precision.

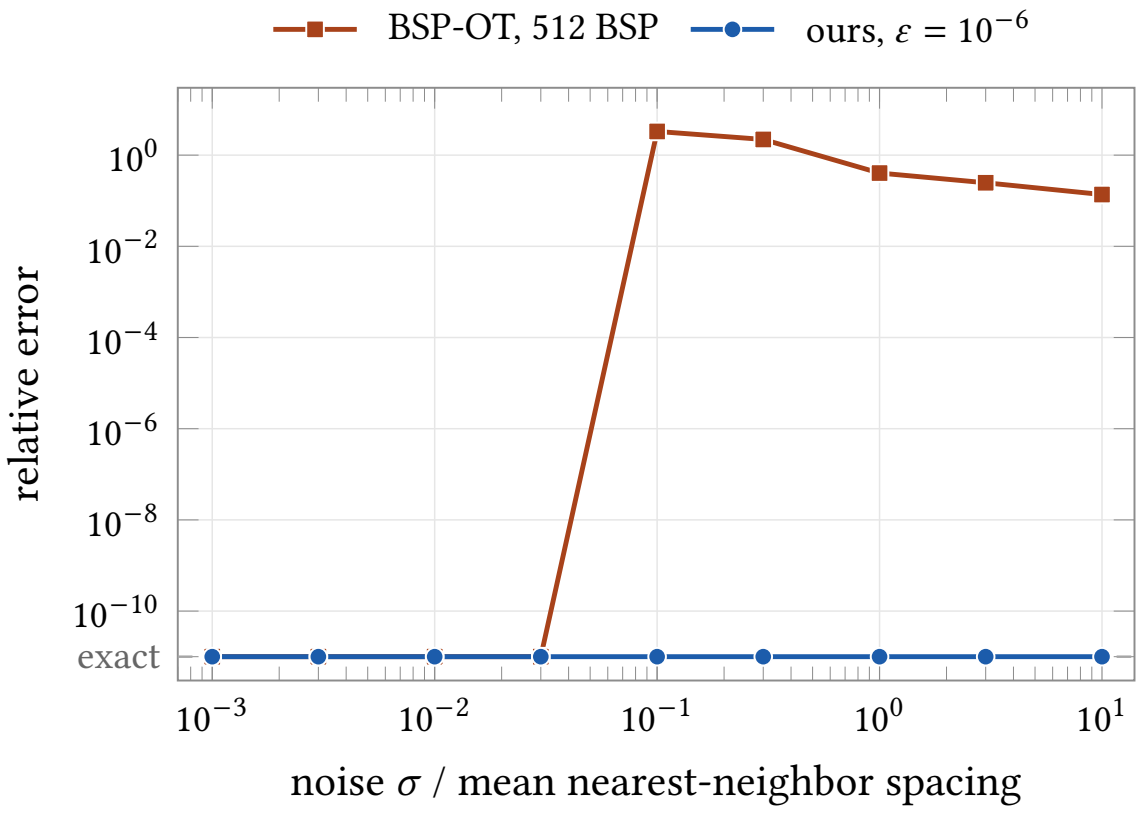


Fig. 4. Relative error of the assignment from $X$ to $X + \sigma \mathcal{N}(0, I)$, $n$ = 10k, averaged over 3 runs. Ours takes at most 0.19 s, BSP-OT from 0.3 to 1.1 s.



\end{document}